\pdfoutput=1
\documentclass[9pt,twocolumn,twoside,a4paper]{extarticle}
\usepackage[T1]{fontenc}
\usepackage[utf8]{inputenc}
\usepackage{courier}
\usepackage{mathptmx}
\usepackage[scaled=0.90]{helvet}
\AtBeginDocument{\let\hbar\hslash}
\usepackage{amsmath,amssymb,mathtools,bm}
\usepackage{graphicx}
\usepackage{booktabs}
\usepackage{tabularx}
\usepackage{needspace}
\usepackage{xcolor}
\definecolor{natblue}{HTML}{143A66}
\definecolor{natgray}{HTML}{4A5568}
\definecolor{accent}{HTML}{174A7C}
\usepackage[a4paper,top=14.8mm,bottom=15.2mm,left=17.5mm,right=17.5mm,columnsep=5.4mm,headheight=13.6pt,headsep=4.5mm,footskip=7.5mm]{geometry}
\usepackage{fancyhdr}
\usepackage[font={footnotesize,sf},labelfont={bf},labelsep=space,skip=4pt]{caption}
\DeclareCaptionLabelSeparator{natpipe}{\hspace{0.35em}|\hspace{0.35em}}
\DeclareCaptionFont{sifont}{\fontsize{9.4}{11.3}\selectfont\rmfamily}
\renewcommand{\figurename}{Fig.}
\usepackage[super,comma,sort&compress]{natbib}
\makeatletter
\renewcommand*{\NAT@spacechar}{\kern0.05em}
\makeatother
\usepackage[colorlinks=true,linkcolor=natblue,citecolor=natblue,urlcolor=natblue]{hyperref}
\hypersetup{
  pdftitle={One quantum contact law unifies lattice and plasma fusion},
  pdfauthor={M. C. Levy},
  pdfsubject={Nuclear and Plasma Physics},
  pdfcreator={LaTeX with hyperref}
}
\usepackage{microtype}
\IfFileExists{balance.sty}{\usepackage{balance}}{}

\renewcommand{\headrulewidth}{0.25pt}
\fancypagestyle{plain}{\fancyhf{}\renewcommand{\headrulewidth}{0pt}\fancyfoot[C]{\sffamily\scriptsize\color{natgray}\thepage}}

\renewcommand{\topfraction}{0.92}
\renewcommand{\bottomfraction}{0.88}
\renewcommand{\textfraction}{0.07}
\renewcommand{\floatpagefraction}{0.86}

\newcommand{\natsubhead}[1]{\needspace{4\baselineskip}\vspace{5.3pt plus 1.4pt minus 1pt}\noindent{\sffamily\bfseries\fontsize{9.6}{11.2}\selectfont\color{natblue} #1}\par\nopagebreak\vspace{1.4pt}\noindent\ignorespaces}
\newcommand{\methsubhead}[1]{\needspace{4\baselineskip}\vspace{4.6pt plus 1.1pt minus 0.8pt}\noindent{\sffamily\bfseries\fontsize{9.0}{10.6}\selectfont #1}\par\nopagebreak\vspace{1.0pt}\noindent\ignorespaces}
\newcommand{\backsubhead}[1]{\vspace{3.8pt plus 0.8pt minus 0.6pt}\noindent{\sffamily\bfseries\fontsize{8.8}{10.4}\selectfont #1}\hspace{0.45em}}

\newcounter{suppnote}
\renewcommand{\thesuppnote}{\arabic{suppnote}}
\newcommand{\suppsec}[1]{\needspace{4\baselineskip}\vspace{4.0pt}\refstepcounter{suppnote}\noindent{\sffamily\bfseries\fontsize{12.0}{14.2}\selectfont\color{accent} Supplementary Note \thesuppnote: #1}\par\vspace{1.5pt}\nopagebreak}

\makeatletter
\renewenvironment{thebibliography}[1]{\natsubhead{References}\footnotesize
  \list{\@biblabel{\@arabic\c@enumiv}}{\settowidth\labelwidth{\@biblabel{#1}}\leftmargin\labelwidth
    \advance\leftmargin\labelsep
    \itemsep=0.9pt plus 0.2pt
    \parsep=0pt
    \usecounter{enumiv}\let\p@enumiv\@empty
    \renewcommand\theenumiv{\@arabic\c@enumiv}}\renewcommand\@biblabel[1]{##1.}\sloppy\clubpenalty4000\@clubpenalty\clubpenalty\widowpenalty4000}{\endlist}
\makeatother
\begin{document}
\twocolumn[{\noindent{\color{natblue}\rule{\textwidth}{1.4pt}}\\[3pt]
  \noindent{\sffamily\bfseries\footnotesize\color{natblue} PREPRINT \textbar\ NUCLEAR \& PLASMA PHYSICS}\\[4pt]
  \noindent{\sffamily\bfseries\fontsize{15.8}{18.2}\selectfont One quantum contact law unifies lattice and plasma fusion\par}
  \vspace{5pt}
  \noindent{\sffamily\bfseries\normalsize M.~C.~Levy\textsuperscript{1,*}\par}
  \vspace{2pt}
  \noindent{\sffamily\footnotesize\color{natgray} \textsuperscript{1}Wolfson College, University of Oxford, Linton Road, Oxford OX2 6UD, UK.\par}
  \vspace{6pt}
  \noindent{\sffamily\bfseries\fontsize{9.0}{11.2}\selectfont Nuclear fusion rates in cold bound matter -- pycnonuclear stellar crystals\cite{r1}, diatomic molecules\cite{r2} and muonic ions\cite{r3} -- and thermonuclear reactivities in hot plasmas\cite{r4,r5} have long been formulated in separate variables, leaving sub-kiloelectronvolt reaction plateaus and unloading bursts in driven metal lattices\cite{r6,r7,r8} without an agreed standard quantum-mechanical baseline. Here we show that equating the $s$-wave quantum scattering cross section to the low-energy Gamow form cancels the $1/E$ de~Broglie flux factor identically, isolating an invariant dimensionless short-range nuclear contact strength $P_S(0) = 2\mu S(0)/(\pi\hbar^2)$ ($0.168$ for $d+d$) and leaving only attempt frequency $\nu_{\mathrm{att}}$ and barrier action $\tau$ to vary: $\Lambda = \nu_{\mathrm{att}}P_S(0)\mathrm{e}^{-\tau}$. This exact partial-wave law collapses $168$ orders of magnitude of barrier-suppressed rates onto one parameter-free curve, matches the exact constant-$S(0)$ Maxwellian integral within $0.14\%$ up to $10\,\mathrm{keV}$, unifies five canonical fusion fuels ($1\text{--}1,000\,\mathrm{keV}$) via Wigner--Eisenbud $R$-matrix unitarity, and bounds fractional-Laplacian tunnelling to $|\mu_L - 2| \le 0.02$. We show that this unified law quantitatively bounds recent metal-deuteride observations\cite{r6,r8} within standard quantum mechanics and resolves Schwinger's famous lattice-fusion paradox\cite{r9}.\par}
  \vspace{8pt}
}]
\thispagestyle{plain}
\begingroup\NoHyper\renewcommand\thefootnote{*}\footnotetext{Electronic address: \href{mailto:matthew.levy@wolfson.ox.ac.uk}{matthew.levy@wolfson.ox.ac.uk}}\endNoHyper\endgroup

{\fontsize{9.4}{11.0}\selectfont
Sub-barrier nuclear fusion occurs across environments spanning more than twenty orders of magnitude in density and temperature: inside main-sequence solar cores\cite{r4}, ultra-dense carbon--oxygen white-dwarf Wigner crystals\cite{r1,r10}, muonic molecular ions\cite{r3,r11,r12}, electrochemically or ion-beam driven transition-metal deuterides\cite{r2,r6,r13,r14,r7,r8,r15}, and multi-kiloelectronvolt inertial-confinement plasmas\cite{r5,r16,r17,r18}. Although classical nuclear reaction theory established asymptotic links between continuum astrophysical $S$-factors and bound-state overlap integrals\cite{r2,r3,r19,r20}, operational calculations across these disciplines still rely on two disconnected prescriptions. Plasma physics integrates binary scattering cross sections $\sigma(E)$ over Maxwell--Boltzmann velocity distributions\cite{r19}, whereas molecular and condensed-matter treatments multiply a localized contact probability density $|\psi(0)|^2$ by an empirical reaction constant $A = \lim_{v\to 0}v\sigma/C_0^2(\eta_G)$\cite{r2,r3,r20}.

This operational split has long obscured the interpretation of low-energy solid-state fusion measurements\cite{r6,r14,r7,r8,r15,r9}. Whenever sub-kiloelectronvolt beam-target or electrochemical deuteride experiments detect yields above bare-nucleus Gamow extrapolations, fitting an effective static electron screening energy $U_e$ to continuum cross sections routinely yields $300\text{--}800\,\mathrm{eV}$, far exceeding the $55\text{--}70\,\mathrm{eV}$ equilibrium ceiling permitted by rigorous many-body bounds\cite{r13} and density-functional (DFT) host calculations\cite{r20}. Because interstitial pairs do not approach as asymptotic plane waves carrying geometric flux $\propto 1/E$, comparing solid-state count rates against thermal or beam reactivities without removing the continuum kinematic divergence blurs the boundary between static electronic screening, non-equilibrium mechanical recoil, and genuine departures from standard quantum mechanics.

In this Article, we remove that kinematic split directly from partial-wave scattering unitarity (Fig.~\ref{fig:universal}a,b; complete derivations and tabulated parameters appear in Supplementary Notes~\ref{sec:sn1}--\ref{sec:sn5} and Supplementary Tables~\ref{tab:s1}--\ref{tab:s2}). First, cancelling the $1/E$ reduced de~Broglie area defines a dimensionless zero-range nuclear contact strength $P_S(0)$ (distinct from the thermodynamic Tan contact governing $1/k^4$ momentum tails in ultracold atomic gases\cite{r21}) that unites bound-cage decay rates with thermal plasma reactivities across 73 orders of magnitude from $\mathrm{D}_2$ to $(dd\mu)^+$ and 168 decades down to unperturbed PdD (Fig.~\ref{fig:universal}b) while competing directly against Coulomb barrier attenuation $\exp(-\tau)$ across 39 orders of magnitude in nuclear coupling (Fig.~\ref{fig:unitarity}a). Second, embedding $P_S(0)$ in normalized Lane--Thomas $R$-matrix poles\cite{r22,r23} enforces multi-fuel partial-wave unitarity up to $1\,\mathrm{MeV}$ (Fig.~\ref{fig:unitarity}b) while resolving Julian Schwinger's lattice-fusion paradox\cite{r9} through intrinsic barrier stiffness, sub-$200\,\mathrm{eV}$ radiative capture crossover, and relativistic microcausality (Fig.~\ref{fig:rebound}a). Third, separating equilibrium host screening from sparse unloading slip avalanches and concerted $\mathrm{D}_3^+$ cage rebounds quantitatively bounds driven-deuteride yields (Fig.~\ref{fig:rebound}b) while capping cold-solid beam gain far below breakeven via a Cold-Electron Stopping Theorem (Fig.~\ref{fig:stopping}). Finally, bridging discrete Planck cage oscillators to Gamow plasmas under Riesz fractional-Laplacian dispersion excludes space-fractional solid-state conjectures and bounds quantum tunnelling exponents to $|\mu_L - 2| \le 0.02$ across multi-fuel and sub-kiloelectronvolt regimes (Fig.~\ref{fig:bridge}a,b).

\begin{figure*}[!t]
\centering
\includegraphics[width=0.97\textwidth]{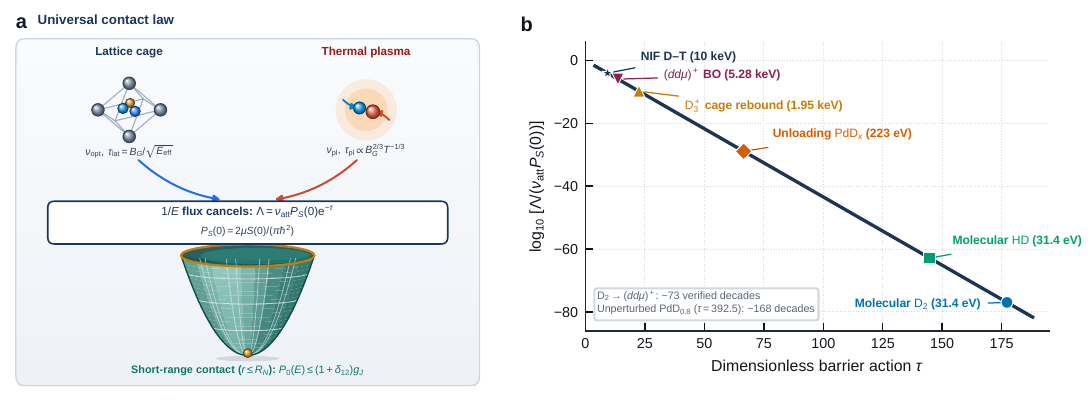}
\caption{\textbf{Universal nuclear contact law across bound cages and thermal plasmas.} \textbf{a}, Exact $1/E$ de~Broglie flux cancellation unites bound lattice cages ($\nu_{\mathrm{opt}}$, $\tau_{\mathrm{lat}} = B_G/\sqrt{E_{\mathrm{eff}}}$) and thermal plasmas ($\nu_{\mathrm{pl}}$, $\tau_{\mathrm{pl}} \propto B_G^{2/3}T^{-1/3}$) into $\Lambda = \nu_{\mathrm{att}}P_S(0)\exp(-\tau)$ while preserving short-range partial-wave unitarity $P_0(E) \le (1+\delta_{12})g_J$ inside $r \le R_N$. \textbf{b}, Normalized transition probability per attempt, $\log_{10}[\Lambda/(\nu_{\mathrm{att}}P_S(0))] = -\tau/\ln 10$, collapsing ${\sim}73$ verified decades from molecular $\mathrm{D}_2$ ($31.38\,\mathrm{eV}$, $1.66\times 10^{-64}\,\mathrm{s}^{-1}$) and $\mathrm{HD}$ ($31.38\,\mathrm{eV}$, $3.46\times 10^{-56}\,\mathrm{s}^{-1}$) through unloading $\mathrm{PdD}_x$ ($223\,\mathrm{eV}$) and $\mathrm{D}_3^+$ cage rebound ($1.95\,\mathrm{keV}$) to Born--Oppenheimer (BO) muonic $(dd\mu)^+$ ($\tau_{\mathrm{BO}} = 13.66$) and National Ignition Facility (NIF) D--T ($10\,\mathrm{keV}$), with unperturbed $\mathrm{PdD}_{0.8}$ ($\tau = 392.5$, $5.8\times 10^{-159}\,\mathrm{s}^{-1}$) extending the span to ${\sim}168$ decades.}
\label{fig:universal}
\end{figure*}

\natsubhead{De Broglie flux cancellation and contact law}
Consider two nuclei with electric charges $Z_1e$ and $Z_2e$, bare nuclear masses $m_1$ and $m_2$, reduced mass $\mu = m_1m_2/(m_1+m_2)$, nuclear spins $I_1$ and $I_2$, and centre-of-mass kinetic energy $E = \hbar^2k^2/(2\mu)$, where $\hbar = h/(2\pi)$ is the reduced Planck constant and $k$ is the relative wave number. In nuclear astrophysics, the low-energy $s$-wave ($\ell = 0$) fusion cross section is parameterized as $\sigma(E) = [S(E)/E]\exp(-B_G/\sqrt{E})$, where $S(E)$ is the astrophysical $S$-factor, $S(0) = \lim_{E\to 0}S(E)$ is its zero-energy limit, $B_G = \pi Z_1Z_2\alpha_{\mathrm{em}}\sqrt{2\mu c^2}$ is the Gamow barrier constant, $\alpha_{\mathrm{em}} = e^2/(4\pi\varepsilon_0\hbar c)$ is the fine-structure constant, $\varepsilon_0$ is the vacuum permittivity, and $c$ is the speed of light\cite{r4,r19}. In non-relativistic quantum scattering theory, partial-wave unitarity writes the spin-averaged $\ell = 0$ reaction cross section as $\sigma_0(E) = (\pi/k^2)P_0(E)$, where $\pi/k^2 = \pi\hbar^2/(2\mu E)$ is the reduced de~Broglie target area and $P_0(E) \equiv (1+\delta_{12})\sum_J g_J[1 - |\eta_{0,J}(E)|^2]$ is the spin-weighted $s$-wave reaction probability, with statistical weight $g_J = (2J+1)/[(2I_1+1)(2I_2+1)]$ for total channel spin $J$, elastic $S$-matrix amplitude $\eta_{0,J}(E)$, and Kronecker symbol $\delta_{12} = 1$ for identical nuclei ($\delta_{12} = 0$ otherwise)\cite{r22,r23}. Equating $\sigma_0(E)$ and $\sigma(E)$ as $E \to 0$ cancels the $1/E$ geometric flux divergence identically:
\begin{equation}
P_0(E) = P_S(0)\exp\left(-\frac{B_G}{\sqrt{E}}\right), \qquad P_S(0) \equiv \frac{2\mu S(0)}{\pi\hbar^2}.
\label{eq:contact}
\end{equation}

Removing $1/E$ collapses bound quantum cages and thermalized plasmas onto a single microscopic transition rate per pair (with volumetric plasma rate $R_{12} = [n_1n_2/(1+\delta_{12})]\langle\sigma v\rangle$ for species number densities $n_1$ and $n_2$),
\begin{equation}
\Lambda = \nu_{\mathrm{att}}\,P_S(0)\exp(-\tau),
\label{eq:ratelaw}
\end{equation}
where $\nu_{\mathrm{att}}$ is the host attempt frequency and $\tau$ is the dimensionless sub-barrier phase-space action (Supplementary Note~\ref{sec:sn1} and Supplementary Table~\ref{tab:s1}). Equations~\eqref{eq:contact} and~\eqref{eq:ratelaw} give direct physical intuition for both dimensionless quantities plotted side by side in Fig.~\ref{fig:unitarity}a. Whereas $\tau = 2\hbar^{-1}\int_0^{r_c}|p(r)|\,dr$ counts how many de~Broglie e-foldings the relative wavefunction decays across the classical Coulomb barrier up to turning radius $r_c = Z_1Z_2\alpha_{\mathrm{em}}\hbar c/E_{\mathrm{eff}}$, $P_S(0)$ measures the intrinsic short-range nuclear conversion strength per quantum of $s$-wave phase space once the pair reaches nuclear contact ($r \le R_N$). Because $\exp(-B_G/\sqrt{E})$ extrapolates a point-nucleus $1/r$ potential all the way to $r = 0$, $P_S(0)$ is an unbounded coupling constant rather than a probability capped at unity: truncating the Wentzel--Kramers--Brillouin (WKB) barrier at a finite nuclear contact radius $R_N$ contributes $\exp\bigl(4\sqrt{2\mu c^2 Z_1Z_2\alpha_{\mathrm{em}}R_N/(\hbar c)}\bigr)$ alongside compound-nucleus poles, while physical transmission $P_0(E)$ remains strictly bounded below $(1+\delta_{12})g_J$ across the entire sub-barrier regime. Evaluated with CODATA bare nuclear masses (Fig.~\ref{fig:unitarity}a and Supplementary Table~\ref{tab:s1}), $\log_{10}P_S(0)$ spans 39 decades on both sides of zero while competing directly against negative sub-barrier suppression $\log_{10}(\mathrm{e}^{-\tau}) = -\tau/\ln 10$ ($\tau_{\mathrm{lat}} \propto Z_1Z_2\mu^{1/2}E_{\mathrm{eff}}^{-1/2}$, $\tau_{\mathrm{pl}} \propto Z_1^{2/3}Z_2^{2/3}\mu^{1/3}T^{-1/3}$): from weak $p+p$ ($\log_{10}P_S(0) = -24.51$, $\log_{10}\mathrm{e}^{-\tau_{\mathrm{pl}}} = -3.01$ at $10\,\mathrm{keV}$) and radiative $p+d$ ($-6.66$, $-3.31$), through strong $d+d$ ($P_S(0) = 0.1676$, $\log_{10}P_S(0) = -0.78$, $-3.79$) to the $d+t$ optimum where positive nuclear coupling ($P_S(0) = 21.54$, $\log_{10}P_S(0) = +1.33$) meets a still-modest barrier ($\log_{10}\mathrm{e}^{-\tau_{\mathrm{pl}}} = -4.03$, $\tau_{\mathrm{pl}} = 9.28$), before higher $Z_1Z_2$ deepens $-\tau_{\mathrm{pl}}/\ln 10$ across $d+{}^3\mathrm{He}$ ($+1.02$, $-6.39$), ${}^3\mathrm{He}+{}^3\mathrm{He}$ ($+1.08$, $-10.93$), $p+{}^{11}\mathrm{B}$ ($+2.44$, $-10.77$)\cite{r24}, CNO $p+{}^{14}\mathrm{N}$ ($-2.62$, $-13.56$), and pycnonuclear $^{12}\mathrm{C}+{}^{12}\mathrm{C}$ ($+14.16$, $-74.94$)\cite{r10}.

Host physics enters equation~\eqref{eq:ratelaw} solely through $(\nu_{\mathrm{att}}, \tau)$. For a localized pair vibrating at radial optical frequency $\nu_{\mathrm{opt}}$ with effective turning-point energy $E_{\mathrm{eff}} = E_{\mathrm{cm}} + U_e$, matching a normalized 3D $s$-wave bound orbital to the regular Coulomb wavefunction $F_0(\eta_G,kr) \to C_0(\eta_G)kr$ (Sommerfeld parameter $\eta_G = B_G/[2\pi\sqrt{E}]$) recovers $A|\psi(0)|^2$ with exact prefactor unity for $\nu_{\mathrm{att}} = \nu_{\mathrm{opt}}$ and $\tau_{\mathrm{lat}} = B_G/\sqrt{E_{\mathrm{eff}}}$ (Supplementary Note~\ref{sec:sn1}). For a 3D Maxwellian plasma at temperature $T$ with thermal de~Broglie wavelength $\lambda_T = h/\sqrt{2\pi\mu k_BT}$, saddle-point integration around the Gamow peak $E_0(T) = (B_G k_BT/2)^{2/3} = \frac{1}{3}\tau_{\mathrm{pl}}k_BT$ gives $\tau_{\mathrm{pl}}(T) = 3[B_G^2/(4k_BT)]^{1/3}$ and $\nu_{\mathrm{pl}} = n\lambda_T^3(k_BT/h)(2/3)\sqrt{\pi\tau_{\mathrm{pl}}}[1 + 5/(12\tau_{\mathrm{pl}}) - 35/(288\tau_{\mathrm{pl}}^2)]$ (separating extrinsic phase-space occupancy $n\lambda_T^3$ inside $\nu_{\mathrm{pl}}$ from the intrinsic pair factor $P_S(0)\mathrm{e}^{-\tau}$), matching exact Gauss--Kronrod quadrature within $0.14\%$ at first order and $0.01\%$ at second order across $k_BT \in [0.2, 10]\,\mathrm{keV}$ (Supplementary Fig.~\ref{fig:s1}b). With zero adjustable nuclear parameters, equation~\eqref{eq:ratelaw} places $\mathrm{D}_2$ ($31.38\,\mathrm{eV}$, $\Lambda = 1.66\times 10^{-64}\,\mathrm{s}^{-1}$) and $\mathrm{HD}$ ($3.46\times 10^{-56}\,\mathrm{s}^{-1}$, tracking Koonin--Nauenberg benchmarks of $3.0\times 10^{-64}$ and $1.0\times 10^{-55}\,\mathrm{s}^{-1}$)\cite{r2}, unloading $\mathrm{PdD}_x$ ($223\,\mathrm{eV}$), $\mathrm{D}_3^+$ cage rebound ($1.95\,\mathrm{keV}$), muonic $(dd\mu)^+$ ($\tau_{\mathrm{BO}} = 13.66$, $E_{\mathrm{eff}} = 5.28\,\mathrm{keV}$, tracking exact three-body $J = 0$ rates of $1.5\times 10^9\,\mathrm{s}^{-1}$)\cite{r3,r11,r12}, and $10\,\mathrm{keV}$ NIF D--T plasmas onto one universal line spanning 73 verified decades ($\mathrm{D}_2$ to $(dd\mu)^+$ $J=0$; 74 to BO), and 168 decades down to unperturbed $\beta$-$\mathrm{PdD}_{0.8}$ ($6.4\,\mathrm{eV}$, $\tau = 392.5$, $5.8\times 10^{-159}\,\mathrm{s}^{-1}$; Fig.~\ref{fig:universal}b and Supplementary Fig.~\ref{fig:s1}a).

\begin{figure*}[!t]
\centering
\includegraphics[width=0.97\textwidth]{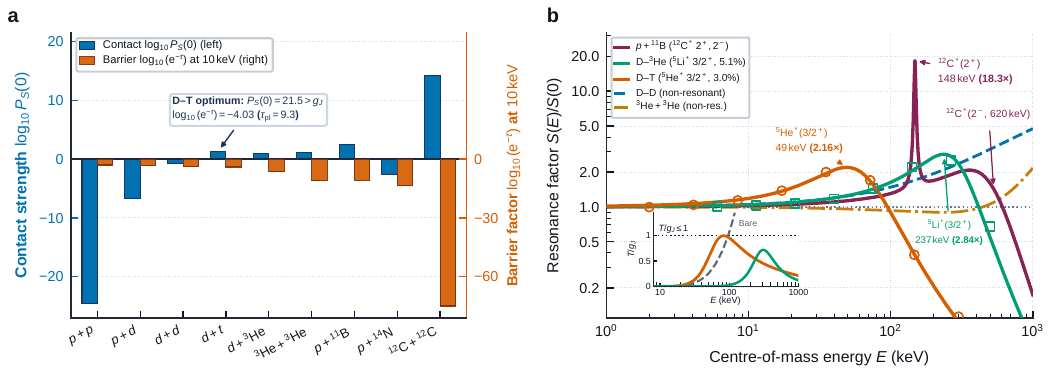}
\caption{\textbf{Nuclear contact competition, compound-nucleus resonances and Wigner--Eisenbud unitarity.} \textbf{a}, Grouped vertical signed-logarithmic dual-axis comparison anchored at unity ($\log_{10} = 0$) of intrinsic nuclear contact strength $\log_{10}P_S(0)$ (left axis, blue bars, from $-24.51$ for weak $p+p$ to $+14.16$ for finite-$R_N$ $^{12}\mathrm{C}+{}^{12}\mathrm{C}$) and Coulomb barrier attenuation $\log_{10}(\mathrm{e}^{-\tau_{\mathrm{pl}}}) = -\tau_{\mathrm{pl}}/\ln 10$ at $k_BT = 10\,\mathrm{keV}$ (right axis, vermilion bars, from $-3.01$ for $p+p$ and $-4.03$ at the $d+t$ optimum to $-74.94$ for $^{12}\mathrm{C}+{}^{12}\mathrm{C}$) across nine canonical reactions (Supplementary Table~\ref{tab:s1}). \textbf{b}, Spectroscopic resonance enhancement $S(E)/S(0) \equiv P_0(E)/[P_S(0)\mathrm{e}^{-B_G/\sqrt{E}}]$ across $1\text{--}1,000\,\mathrm{keV}$ resolving the $^5\mathrm{He}^*(3/2^+,\,49\,\mathrm{keV};\,2.16\times)$ and $^5\mathrm{Li}^*(3/2^+,\,237\,\mathrm{keV};\,2.84\times)$ Lane--Thomas poles against Bosch--Hale benchmarks (open symbols; $3.0\%$ and $5.1\%$ r.m.s.)\cite{r19}, the narrow $^{12}\mathrm{C}^*(2^+,\,148\,\mathrm{keV};\,18.3\times)$ and broad $s$-wave $^{12}\mathrm{C}^*(2^-,\,620\,\mathrm{keV})$ poles in $p+{}^{11}\mathrm{B}$\cite{r24}, and non-resonant D--D and $^3\mathrm{He}+{}^3\mathrm{He}$\cite{r4} (physical cross sections $\sigma(E)$ appear in Supplementary Fig.~\ref{fig:s1}c); inset, $s$-wave unitarity saturation $\mathcal{T}(E)/g_J \le 1$ capping D--T at $0.999$ and D--$^3$He at $0.720$ where bare equation~\eqref{eq:contact} breaches unitarity.}
\label{fig:unitarity}
\end{figure*}

\natsubhead{Five-fuel unitarity and Schwinger lattice resolution}
Because $P_S(0)$ exceeds the spin-statistical ceiling $g_J \le 1$ in resonant light fuels ($P_S(0) = 21.54 > g_J = 2/3$ in D--T; $10.57 > 2/3$ in D--$^3$He; $274.1 > 5/8$ in $p+{}^{11}\mathrm{B}$), point-nucleus Gamow extrapolation would violate partial-wave unitarity once $\exp(-B_G/\sqrt{E})$ approaches $g_J/P_S(0)$. Embedding $P_S(0)$ in an exact $E \to 0$-normalized single-level Lane--Thomas $R$-matrix transmission\cite{r22,r23} with formal level energy $E_\lambda$, entrance and exit widths $\Gamma_{\mathrm{in}}(E)$ and $\Gamma_{\mathrm{out}}$, total width $\Gamma_{\mathrm{tot}}(E) = \Gamma_{\mathrm{in}}(E) + \Gamma_{\mathrm{out}}$, threshold factor $N_0 \equiv 1 + [\Gamma_{\mathrm{out}}/(2E_\lambda)]^2$, Coulomb penetrability ratio $\tilde{P}_{\mathrm{C}}(E) \to 1$, and exact Coulomb boundary level shift $\Delta(E)$ ($\Delta(0) = 0$; Supplementary Note~\ref{sec:sn2}),
\begin{equation}
\mathcal{T}(E) = \frac{P_S(0)\,N_0\,\tilde{P}_{\mathrm{C}}(E)\,e^{-B_G/\sqrt{E}}}{\bigl[1 - (E - \Delta(E))/E_\lambda\bigr]^2 + \bigl[\Gamma_{\mathrm{tot}}(E)/(2E_\lambda)\bigr]^2} \le g_J,
\label{eq:rmatrix}
\end{equation}
enforces $4\Gamma_{\mathrm{in}}\Gamma_{\mathrm{out}} \le \Gamma_{\mathrm{tot}}^2$ automatically. Stripping out the $1/E\,\mathrm{e}^{-B_G/\sqrt{E}}$ Gamow variation via $S(E)/\allowbreak S(0) = \allowbreak \mathcal{T}(E)/\allowbreak [P_S(0)\mathrm{e}^{-B_G/\sqrt{E}}]$ exposes every compound-nucleus pole while converging identically to unity as $E \to 0$ (Fig.~\ref{fig:unitarity}b, Supplementary Fig.~\ref{fig:s1}c, and Supplementary Table~\ref{tab:s2}): equation~\eqref{eq:rmatrix} matches Bosch--Hale benchmarks within $3.0\%$ r.m.s.\ across the $^5\mathrm{He}^*(3/2^+)$ resonance in D--T ($1\text{--}300\,\mathrm{keV}$, $2.16\times$ peak in $S(E)/S(0)$ at $49\,\mathrm{keV}$ and $4.96\,\mathrm{b}$ peak in $\sigma(E)$ at $66\,\mathrm{keV}$, saturating unitarity at $\mathcal{T}/g_J = 0.999$) and within $5.1\%$ r.m.s.\ across $^5\mathrm{Li}^*(3/2^+)$ in D--$^3$He ($5\text{--}500\,\mathrm{keV}$, $2.84\times$ at $237\,\mathrm{keV}$), alongside two-pole $p+{}^{11}\mathrm{B}$ (narrow $p$-wave $^{12}\mathrm{C}^*\,2^+$ reaching $18.3\times S(0)$ at $148\,\mathrm{keV}$ plus broad $s$-wave $2^-$ at $620\,\mathrm{keV}$ saturating $0.72\,\mathrm{b}$) and non-resonant effective-range D--D and ${}^3\mathrm{He}+{}^3\mathrm{He}$ up to $1\,\mathrm{MeV}$.

In the deep sub-barrier lattice regime ($\tau_{\mathrm{lat}} \gg 1$), equation~\eqref{eq:ratelaw} directly resolves Julian Schwinger's lattice-fusion paradox\cite{r9} without invoking anomalous nuclear mechanisms (Fig.~\ref{fig:rebound}a, Table~\ref{tab:protocols}, and Supplementary Note~\ref{sec:sn3}). Differentiating $\tau_{\mathrm{lat}}(E_{\mathrm{eff}}) = B_G/\sqrt{E_{\mathrm{eff}}}$ defines the intrinsic real-energy WKB barrier stiffness $E_{\mathrm{stiff}}$ governing linear rate perturbations:
\begin{equation}
\frac{\delta\Lambda}{\Lambda} = -\delta\tau_{\mathrm{lat}} = \frac{\delta E_{\mathrm{eff}}}{E_{\mathrm{stiff}}}, \quad E_{\mathrm{stiff}} \equiv \left(-\frac{\partial\tau_{\mathrm{lat}}}{\partial E_{\mathrm{eff}}}\right)^{-1} = \frac{2E_{\mathrm{eff}}}{\tau_{\mathrm{lat}}}.
\label{eq:stiffness}
\end{equation}
Physically, $E_{\mathrm{stiff}} = 2E_{\mathrm{eff}}^{3/2}/B_G$ is the kinetic-energy push required to boost sub-barrier tunnelling by one e-folding. At $E_{\mathrm{eff}} = 223\,\mathrm{eV}$ in $d+d$ ($\tau_{\mathrm{lat}} = 66.5$), $E_{\mathrm{stiff}} = 6.71\,\mathrm{eV}$ ($58.2\,\mathrm{eV}$ at $1\,\mathrm{keV}$ in $d+t$; Supplementary Table~\ref{tab:s1}). Warming $\mathrm{PdD}_{0.8}$ from $80$ to $400\,\mathrm{K}$ raises the mean Planck energy of its $9.55\,\mathrm{THz}$ radial optical-phonon mode ($h\nu_{\mathrm{opt}} = 39.5\,\mathrm{meV}$) from $19.88$ to $38.16\,\mathrm{meV}$ ($\delta E_{\mathrm{eff}} = 18.28\,\mathrm{meV}$); against $E_{\mathrm{stiff}} = 6.71\,\mathrm{eV}$, this shifts $\Lambda$ by only $+0.273\%$ (Fig.~\ref{fig:rebound}a inset), while symmetric weak THz phonon modulation $\delta E_0\cos(\omega_{\mathrm{opt}}t)$ cancels at first order and perturbs cycle-averaged rates only at $\mathcal{O}[(\delta E_0/E_{\mathrm{stiff}})^2] \ll 10^{-6}$. Reported temperature sensitivities in loaded deuterides therefore reflect deuterium diffusivity, phase-unloading kinetics, and defect stress relief rather than thermal barrier softening.

Equation~\eqref{eq:ratelaw} also settles Schwinger's $p+d$ isotopic proposal\cite{r9}. Although radiative capture $p+d \to {}^3\mathrm{He}+\gamma$ carries a $7.6\times 10^5$-fold smaller nuclear contact strength than strong $d+d$ ($P_S^{pd} = 2.19\times 10^{-7}$ versus $P_S^{dd} = 0.1676$), its lighter reduced mass lowers the Gamow constant from $B_G^{dd} = 31.40\,\mathrm{keV}^{1/2}$ to $B_G^{pd} = 25.64\,\mathrm{keV}^{1/2}$. The ratio $\Lambda_{pd}/\Lambda_{dd} = (P_S^{pd}/P_S^{dd})\exp[(B_G^{dd}-B_G^{pd})/\sqrt{E_{\mathrm{eff}}}]$ overtakes unity below $E_{\mathrm{cross}}^{(1)} = [(B_G^{dd}-B_G^{pd})/\ln(P_S^{dd}/P_S^{pd})]^2 = 180.6\,\mathrm{eV}$ ($2.13\times$ per pair at $162\,\mathrm{eV}$, $4.26\times$ below $E_{\mathrm{cross}}^{\mathrm{bulk}} = 200.6\,\mathrm{eV}$ in equimolar $\mathrm{PdH}_{0.4}\mathrm{D}_{0.4}$ via the $2\times$ combinatorial pair factor, and $2.1\times 10^8\times$ in molecular $\mathrm{HD}/\mathrm{D}_2$ at $31.38\,\mathrm{eV}$; Fig.~\ref{fig:rebound}a). Yet at the nuclear vertex, relativistic microcausality forbids Schwinger's radiationless phonon dump: the reaction light-travel scale $c\tau_{\mathrm{nuc}} \sim \hbar c/Q \approx 35.9\,\mathrm{fm}$ ($Q = 5.49\,\mathrm{MeV}$) is $10^4$ times smaller than the nearest-neighbour Pd spacing ($d_{\mathrm{Pd\text{--}Pd}} = 2.85\times 10^5\,\mathrm{fm}$), prohibiting coherent conversion into $1.39\times 10^8$ optical phonons and mandating real $5.49\,\mathrm{MeV}$ $\gamma$ emission.

\begin{figure*}[!t]
\centering
\includegraphics[width=0.97\textwidth]{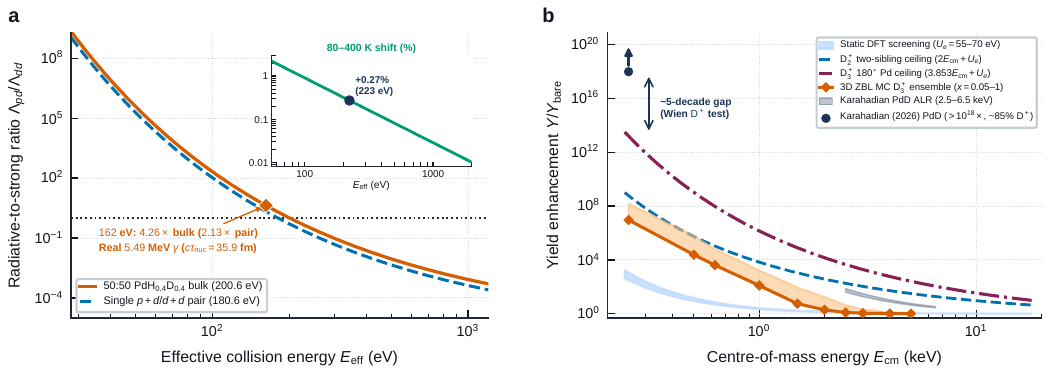}
\caption{\textbf{Resolution of Schwinger's lattice-fusion paradox and sub-kiloelectronvolt driven-deuteride yields.} \textbf{a}, Sub-kiloelectronvolt radiative-to-strong yield ratio $\Lambda_{pd}/\Lambda_{dd}$ crossing unity below $E_{\mathrm{cross}}^{(1)} = 180.6\,\mathrm{eV}$ per pair ($2.13\times$ at $162\,\mathrm{eV}$) and $E_{\mathrm{cross}}^{\mathrm{bulk}} = 200.6\,\mathrm{eV}$ in equimolar $\mathrm{PdH}_{0.4}\mathrm{D}_{0.4}$ ($4.26\times$ at $162\,\mathrm{eV}$, emitting real $5.49\,\mathrm{MeV}$ $\gamma$ rays); inset, $80\text{--}400\,\mathrm{K}$ Planck optical-phonon rate shift $\delta\Lambda/\Lambda$ versus $E_{\mathrm{eff}}$ ($+0.27\%$ at $223\,\mathrm{eV}$). \textbf{b}, Driven-deuteride $d+d$ yield enhancement $Y/Y_{\mathrm{bare}}$ comparing static DFT screening ($U_e = 55\text{--}70\,\mathrm{eV}$), the $\mathrm{D}_2^+$ two-sibling ceiling ($2E_{\mathrm{cm}}+U_e$), the analytical $180^\circ$ head-on $\mathrm{D}_3^+$ Pd ceiling ($3.853E_{\mathrm{cm}}+U_e$, reaching $1.62\times 10^{13}\times$ at $0.25\,\mathrm{keV}$ for $U_e = 65\,\mathrm{eV}$), and $10^6$-trajectory 3D Ziegler--Biersack--Littmark (ZBL) Monte Carlo ensemble averages ($9.32\times 10^6\text{--}1.55\times 10^8\times$ across $x = 0.05\text{--}1$) against Karahadian et al.'s\cite{r8} published PdD $>10^{18}\times$ lower bound at $0.25\,\mathrm{keV}$ (${\sim}85\%$ $\mathrm{D}^+$ beam) and $2.5\text{--}6.5\,\mathrm{keV}$ effective-screening fit ($1.7 \pm 0.2\,\mathrm{keV}$).}
\label{fig:rebound}
\end{figure*}

\begin{table}[!b]
\caption{\textbf{Six-protocol experimental falsification matrix.}}
\label{tab:protocols}
\smallskip
\footnotesize
\resizebox{\columnwidth}{!}{\begin{tabular}{lcl}
\toprule
System / Protocol & Contact-Law Prediction & Experimental Test \\
\midrule
$\mathrm{D}_2$ / $\mathrm{HD}$ ($31.38\,\mathrm{eV}$) & $1.66\times 10^{-64}$ / $3.46\times 10^{-56}\,\mathrm{s}^{-1}$ & BO + public $S(0)$ \\
50:50 $\mathrm{PdH}_{0.4}\mathrm{D}_{0.4}$ ($162\,\mathrm{eV}$) & $2.13\times$ pair ($4.26\times$ bulk) $p+d$ & Real $5.49\,\mathrm{MeV}$ $\gamma$ \\
$10\,\mu\mathrm{s}$ acoustic $\beta\to\alpha$ slip & $F_{\mathrm{Fano}} = 44.3$ ($\bar{m}_b = 43.3$) & Rejects $F = 1$ Poisson \\
$80\text{--}400\,\mathrm{K}$ + $9.55\,\mathrm{THz}$ & $+0.27\%$ shift; THz lock-in null & Rejects phonon pump \\
$0.85\text{--}20\,\mathrm{keV}$ multi-fuel & $|\mu_L - 2| \le 0.02$ ($0.004$ UHV) & Excludes L\'evy QM \\
Cold solid vs.\ plasma & $Q_{\le 10\,\mathrm{keV}} \le 1.27\times 10^{-10}$ ($4.38\times 10^{-7}$ peak) & Spitzer $T_e \gtrsim 3.4\text{--}6\,\mathrm{keV}$ \\
\bottomrule
\end{tabular}}
\end{table}

\natsubhead{Driven-deuteride transients and stopping theorem}
With thermal and phonon pumping ruled out by $E_{\mathrm{stiff}} \gg k_BT$, the unified contact law identifies the two localized mechanical transients responsible for reproducible solid-state deuteride fusion yields while establishing why macroscopic cold solids remain far below energy breakeven (Figs.~\ref{fig:rebound}b and~\ref{fig:stopping}, and Supplementary Note~\ref{sec:sn4}). First, in quiescent bulk $\beta$-$\mathrm{PdD}_{0.8}$, the Leggett--Baym equilibrium electronic screening bound ($E_{\mathrm{bulk}} = 55\,\mathrm{eV}$)\cite{r13} leaves a prohibitive barrier action $\tau_{\mathrm{lat}}(55\,\mathrm{eV}) = 133.9$ ($\mathrm{e}^{-\tau_{\mathrm{lat}}} \approx 10^{-58.2}$). During spontaneous $\beta\to\alpha$ hydride phase unloading\cite{r7}, dislocation-slip fracture avalanches concentrate elastic strain energy ($\omega_* \approx 223\,\mathrm{eV}$) into a sparse active defect fraction $\eta_{\mathrm{neq}} \ll 1$, halving the local barrier action to $\tau_{\mathrm{lat}}(223\,\mathrm{eV}) = 66.5$ ($\mathrm{e}^{-\tau_{\mathrm{lat}}} \approx 10^{-28.9}$). Because the exponential action drop $\Delta\tau_{\mathrm{lat}} = B_G(E_{\mathrm{bulk}}^{-1/2} - \omega_*^{-1/2}) = 67.4$ vastly outweighs spatial sparsity, $Y_{\mathrm{neq}}/Y_{\mathrm{bulk}} = \eta_{\mathrm{neq}}\exp(\Delta\tau_{\mathrm{lat}})$ exceeds uniform $55\,\mathrm{eV}$ bulk fusion by $+23.3$ decades even at $\eta_{\mathrm{neq}} = 10^{-6}$ (remaining $>1$ down to $\eta_{\mathrm{neq}} \sim 10^{-29}$). Temporally, discrete slip avalanches emit fusion products in compound-Poisson bursts within $10\,\mu\mathrm{s}$ acoustic-emission gating windows, yielding a variance-to-mean Fano factor $F_{\mathrm{Fano}} \equiv \mathrm{Var}(N)/\langle N\rangle = 1 + \bar{m}_b = 44.3$ under Poissonian burst multiplicity ($\bar{m}_b \approx 43.3$ events per avalanche versus $F_{\mathrm{Fano}} = 1.01$ for steady ion beams; Supplementary Fig.~\ref{fig:s2}b).

Second, under sub-kiloelectronvolt ion bombardment of vacancy-trapped transition-metal deuterides\cite{r6,r14,r8,r25,r26}, static DFT screening ($U_e = 55\text{--}70\,\mathrm{eV}$)\cite{r20,r27} enhances bare cross sections by only $1.011\text{--}1.014\times$ at $E_{\mathrm{cm}} = 15\,\mathrm{keV}$ ($1.035\text{--}1.045\times$ at $15\,\mathrm{keV}$ lab) and $2.17\text{--}2.66\times$ at $1\,\mathrm{keV}$ c.m.; the $1.15 \pm 0.02\times$ yield increase reported at $15\,\mathrm{keV}$ c.m.\ by Chen et al.\cite{r6} instead reflects \emph{in situ} electrochemical target-deuterium density loading ($n_D$). For molecular beams, two-body $\mathrm{D}_2^+$ sibling transfer ($2E_{\mathrm{cm}} + U_e$) caps $0.25\,\mathrm{keV}$ enhancement at $6.0\times 10^8\times$ ($4.9\times 10^7\times$ bare), whereas an ideal $180^\circ$ head-on rebound of a leading $\mathrm{D}_3^+$ deuteron off $^{106.42}\mathrm{Pd}$ into a trailing sibling boosts centre-of-mass energy by $\omega_{\max}/E_{\mathrm{dir}} = [1 + (m_{\mathrm{Pd}}-m_d)/(m_{\mathrm{Pd}}+m_d)]^2 = 3.853\times$ ($3.684\times$ in $\mathrm{TiD}_2$; Supplementary Fig.~\ref{fig:s2}a)\cite{r28}, setting an analytical kinematic ceiling of $1.62\times 10^{13}\times$ at $0.25\,\mathrm{keV}$ for $U_e = 65\,\mathrm{eV}$ ($1.41\text{--}1.74\times 10^{13}\times$ across $55\text{--}70\,\mathrm{eV}$; $6.19\times 10^{12}\times$ bare). Averaged across impact parameters in $10^6$-trajectory 3D ZBL Monte Carlo ensembles, geometric dilution lowers the $\mathrm{D}_3^+$ ensemble yield at $0.25\,\mathrm{keV}$ to $9.32\times 10^6\text{--}1.55\times 10^8\times$ ($x = 0.05\text{--}1$; Fig.~\ref{fig:rebound}b). Even the head-on $\mathrm{D}_3^+$ ceiling therefore falls ${\sim}5$ decades below the $>10^{18}\times$ enhancement reported at $0.25\,\mathrm{keV}$ in PdD by Karahadian et al.\cite{r8} using an ${\sim}85\%$ atomic $\mathrm{D}^+$ beam (with minority molecular species), making Wien-filter mass selection between $\mathrm{D}_1^+$, $\mathrm{D}_2^+$, and $\mathrm{D}_3^+$ an immediate, decisive test that collapses sibling rebound identically to $1.000\times$ and removes full-energy atomic beam contaminants\cite{r29}.

\begin{figure*}[!t]
\centering
\includegraphics[width=0.63\textwidth]{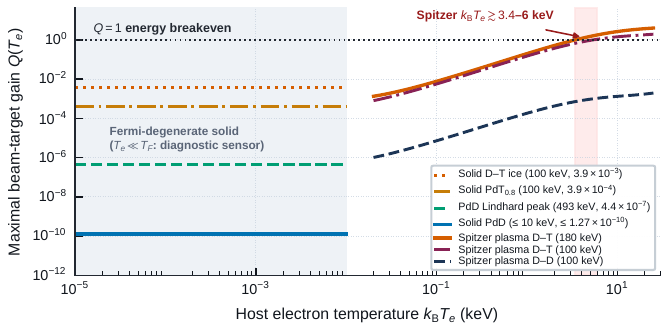}
\caption{\textbf{Cold-Electron Stopping Theorem separating solid nuclear sensors from burning plasmas.} Maximal beam-target fusion gain $Q(T_e)$ versus host electron temperature $k_BT_e$, contrasting Fermi-degenerate solid ceilings from equation~\eqref{eq:s_stopping} ($Q_{\mathrm{beam}}^{\mathrm{solid}} \le 1.27\times 10^{-10}$ for $E_{\mathrm{lab}} \le 10\,\mathrm{keV}$ PdD and $8.31\times 10^{-23}$ at $1\,\mathrm{keV}$; global constant-$S(0)$ D--D Lindhard peak $4.38\times 10^{-7}$ at $E_{\mathrm{lab}} = 492.9\,\mathrm{keV}$; Bragg-saturated $\beta$-$\mathrm{PdT}_{0.8}$ at $100\,\mathrm{keV}$ $3.86\times 10^{-4}$; solid D--T ice at $100\,\mathrm{keV}$ $3.86\times 10^{-3}$) against Spitzer-heated plasmas ($Q > 1$ above $k_BT_e \gtrsim 3.4\text{--}6\,\mathrm{keV}$).}
\label{fig:stopping}
\end{figure*}

Yet macro-averaged across any Fermi-degenerate solid ($T_e \ll T_F \approx 7\,\mathrm{eV}$), Lindhard conduction-electron friction $S_e^{\mathrm{deg}}(E_{\mathrm{lab}}) = \kappa_L\sqrt{E_{\mathrm{lab}}}$ ($\kappa_L = 0.348\,\mathrm{eV}^{1/2}\,\text{\AA}^{-1}$, $11.0\,\mathrm{eV}\,\text{\AA}^{-1}$ at $1\,\mathrm{keV}$ in $\mathrm{PdD}_{0.8}$)\cite{r30} enforces the Cold-Electron Stopping Theorem ($E_{\mathrm{cm}} = f_{\mathrm{cm}}E_{\mathrm{lab}}$, $f_{\mathrm{cm}} = m_2/[m_1+m_2]$; Supplementary Note~\ref{sec:sn4} and Supplementary Fig.~\ref{fig:s2}c):
\begin{equation}
Q_{\mathrm{beam}}^{\mathrm{solid}}(E_{\mathrm{lab},0}) = \frac{\mathcal{Q}_{\mathrm{fus}}}{E_{\mathrm{lab},0}}\int_0^{E_{\mathrm{lab},0}}\frac{n_t\,\sigma(f_{\mathrm{cm}}E_{\mathrm{lab}})}{S_e^{\mathrm{deg}}(E_{\mathrm{lab}})}\,dE_{\mathrm{lab}} \ll 1,
\label{eq:stopping}
\end{equation}
capping thick-target gain via equation~\eqref{eq:s_stopping} at $Q_{\mathrm{beam}}^{\mathrm{solid}} = 8.31\times 10^{-23}$ at $E_{\mathrm{lab}} = 1\,\mathrm{keV}$ ($18.2\,\mathrm{nm}$ Lindhard range), $Q_{\mathrm{beam}}^{\mathrm{solid}} \le 1.27\times 10^{-10}$ for $E_{\mathrm{lab}} \le 10\,\mathrm{keV}$ PdD ($57.5\,\mathrm{nm}$ Lindhard range), $4.38\times 10^{-7}$ at the global constant-$S(0)$ D--D Lindhard peak ($E_{\mathrm{lab}} = 492.9\,\mathrm{keV}$), $3.86\times 10^{-4}$ in Bragg-saturated $100\,\mathrm{keV}$ $\beta$-$\mathrm{PdT}_{0.8}$, and $3.86\times 10^{-3}$ in $100\,\mathrm{keV}$ solid D--T ice. Cold hydrides thus serve as nanometre-skin ($4.4\text{--}57.5\,\mathrm{nm}$ across $0.25\,\mathrm{keV}$ c.m.\ to $10\,\mathrm{keV}$ lab) nuclear diagnostic sensors rather than net-gain reactors; overcoming both degenerate conduction drag and $>10^3{:}1$ Rutherford-to-fusion beam thermalization losses to cross $Q > 1$ requires Spitzer-heated electrons ($S_e^{\mathrm{Sp}} \propto T_e^{-3/2}$) above $k_BT_e \gtrsim 3.4\text{--}6\,\mathrm{keV}$\cite{r18,r31,r32,r33,r34} (Fig.~\ref{fig:stopping}).

\begin{figure*}[!t]
\centering
\includegraphics[width=0.97\textwidth]{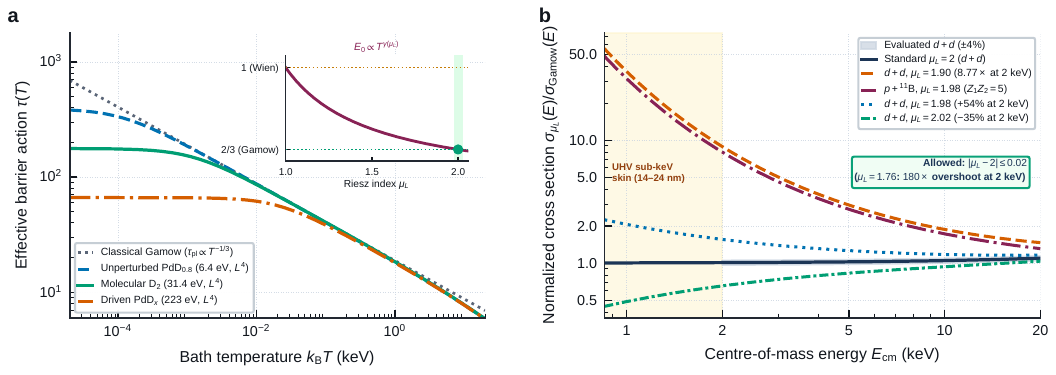}
\caption{\textbf{Gamow--Planck quantum-oscillator bridge and Riesz fractional-Laplacian tunnelling limits.} \textbf{a}, Effective $d+d$ barrier action $\tau(T)$ across $2\times 10^{-5}\text{--}20\,\mathrm{keV}$ showing zero-point Planck oscillator plateaus bridged to the classical $T^{-1/3}$ Gamow plasma law via smooth $L^4$ interpolation $\tau(T) = (\tau_{\mathrm{osc}}^{-4} + \tau_{\mathrm{pl}}^{-4})^{-1/4}$; inset, thermal peak exponent $\gamma(\mu_L) = \mu_L/(2\mu_L-1)$ bridging Planck--Wien scaling ($\mu_L \to 1^+$, $\gamma = 1$) to Schr\"odinger--Gamow scaling ($\mu_L = 2$, $\gamma = 2/3$), with $|\mu_L - 2| \le 0.02$ shaded green. \textbf{b}, Normalized cross section $\sigma_{\mu_L}(E)/\sigma_{\mathrm{Gamow}}(E)$ anchored at $100\,\mathrm{keV}$ across $0.85\text{--}20\,\mathrm{keV}$, contrasting evaluated Bosch--Hale $d+d$ ($\pm 4\%$ band, $2\text{--}20\,\mathrm{keV}$)\cite{r19}, ultra-high-vacuum (UHV) sub-kiloelectronvolt sensitivity ($0.85\,\mathrm{keV}$, $14\text{--}24\,\mathrm{nm}$ stopping skin), charge-amplified $p+{}^{11}\mathrm{B}$ ($Z_1Z_2 = 5$), and the $180\times$ overshoot of space-fractional solid-state models ($\mu_L = 1.76$).}
\label{fig:bridge}
\end{figure*}

\natsubhead{Gamow--Planck bridge and fractional tunnelling limits}
The unified contact law closes by establishing the quantum-statistical and kinetic-dispersion bridge between discrete Planck cage oscillators and continuum Gamow plasmas, yielding stringent multi-decade limits on fractional-Laplacian\cite{r35} and off-shell quantum-tail\cite{r36,r37,r38} modifications to sub-barrier tunnelling (Fig.~\ref{fig:bridge}a,b and Supplementary Note~\ref{sec:sn5}). Thermally, a bound optical cage mode of quantum $\hbar\omega_{\mathrm{opt}}$ evolves with bath temperature $T$ via Planck's oscillator kernel $E_{\mathrm{osc}}(T) = \frac{1}{2}\hbar\omega_{\mathrm{opt}}\coth[\hbar\omega_{\mathrm{opt}}/(2k_BT)]$: for $k_BT \ll \frac{1}{2}\hbar\omega_{\mathrm{opt}}$, zero-point motion freezes $\tau(T)$ onto a flat pycnonuclear plateau independent of $T$, whereas thermal dissociation into the continuum approaches steepest-descent Gamow scaling $\tau_{\mathrm{pl}}(T) \propto T^{-1/3}$, displayed across the crossover by the smooth $L^4$ interpolation $\tau(T) = (\tau_{\mathrm{osc}}^{-4} + \tau_{\mathrm{pl}}^{-4})^{-1/4}$ (Fig.~\ref{fig:bridge}a and Supplementary Note~\ref{sec:sn5}).

Generalizing the non-relativistic Schr\"odinger kinetic operator to a space-fractional Riesz Laplacian, $\hat{H}_{\mu_L} = D_{\mu_L}(-\hbar^2\nabla^2)^{\mu_L/2} + \alpha_C/r$ ($\alpha_C = Z_1Z_2\alpha_{\mathrm{em}}\hbar c$, L\'evy stability index $\mu_L \in (1, 2]$, and scale coefficient $D_{\mu_L}$)\cite{r35}, modifies sub-barrier momentum to $|p(r)| = [(\alpha_C/r - E)/D_{\mu_L}]^{1/\mu_L}$. Evaluating the exact phase-space integral over $r \in (0, r_c]$ ($r_c = \alpha_C/E$) via Euler's Beta-function reflection identity yields the exact Riesz sub-barrier action and generalized Maxwellian peak laws (Supplementary Note~\ref{sec:sn5}):
\begin{equation}
\tau_{\mu_L}(E) = \frac{2\alpha_C}{D_{\mu_L}^{1/\mu_L}\hbar}\,\frac{\pi/\mu_L}{\sin(\pi/\mu_L)}\,E^{-\frac{\mu_L - 1}{\mu_L}},
\label{eq:riesz_tau}
\end{equation}
\begin{equation}
E_0(T) \propto T^{\gamma(\mu_L)}, \quad \gamma(\mu_L) = \frac{\mu_L}{2\mu_L - 1}, \quad \tau_{\mathrm{pl},\mu_L}(T) \propto T^{-\frac{\mu_L - 1}{2\mu_L - 1}}.
\label{eq:riesz_peak}
\end{equation}
Equations~\eqref{eq:riesz_tau} and~\eqref{eq:riesz_peak} reveal the structural boundary of Coulomb tunnelling across dispersion exponents. At standard quadratic dispersion ($\mu_L = 2$, $D_2 = 1/[2\mu]$), the Beta factor $(\pi/2)/\sin(\pi/2) = \pi/2$ recovers $\tau_2(E) = B_G/\sqrt{E}$ and Gamow's $\gamma(2) = 2/3$ peak scaling. As $\mu_L \to 1^+$ (ultrarelativistic massless dispersion), $\gamma(\mu_L) \to 1$ recovers Planck's linear Wien displacement scaling $E_0 \propto k_BT$ (Fig.~\ref{fig:bridge}a inset), while $(\pi/\mu_L)/\sin(\pi/\mu_L) \sim (\mu_L - 1)^{-1} \to \infty$ exposes an exact $1/r$ infrared Coulomb divergence that prohibits unregularized massless barrier penetration.

Empirically, any fractional departure $\mu_L < 2$ softens the energy exponent $p \equiv (\mu_L - 1)/\mu_L < 1/2$ and inflates low-energy cross sections exponentially across decades in $E$ and $Z_1Z_2$. Even under the conservative normalization $\tau_{\mu_L}(E_{\mathrm{ref}}) = \tau_2(E_{\mathrm{ref}})$ at $E_{\mathrm{ref}} = 100\,\mathrm{keV}$ ($\tau_{\mathrm{ref}} = 3.14$ for $d+d$; anchoring $D_{\mu_L}$ at the bare nuclear rest-mass scale $p_0 = \mu c$ produces a $3.10\times$ deviation at $2\,\mathrm{keV}$ already for $\mu_L = 1.98$), $\mu_L = 1.90$ inflates $2\,\mathrm{keV}$ $d+d$ cross sections by $8.77\times$ ($2.90\times$ at $5\,\mathrm{keV}$) and $\mu_L = 1.98$ inflates them by $+54.4\%$ ($+23.5\%$ at $5\,\mathrm{keV}$), whereas $\mu_L = 2.02$ suppresses $2\,\mathrm{keV}$ yields by $-35.2\%$ (Fig.~\ref{fig:bridge}b). Against the $+1.47\%$ Bosch--Hale $S(5\,\mathrm{keV})/S(2\,\mathrm{keV})$ variation and $\le 2\text{--}4\%$ beam-target precision across $2\text{--}20\,\mathrm{keV}$\cite{r19} (anchored at $100\,\mathrm{keV}$), accelerator data pin $|\mu_L - 2| \le 0.02$ across relative momenta $p = \sqrt{2\mu E} \in [1.9, 6.1]\,\mathrm{MeV}/c$ (spanning to $13.7\,\mathrm{MeV}/c$ at $E_{\mathrm{ref}}$). Extending down to ultra-high-vacuum (UHV) deuteride stopping skins at $E_{\mathrm{cm}} = 0.85\,\mathrm{keV}$ ($1.7\,\mathrm{keV}$ lab; $23.7\,\mathrm{nm}$ Lindhard range and ${\sim}14\,\mathrm{nm}$ SRIM depth, compared with $4.4\,\mathrm{nm}$ at $0.25\,\mathrm{keV}$ c.m.\cite{r8}; $\tau_2 = 34.1$, $p = 1.26\,\mathrm{MeV}/c$) amplifies the $\mu_L = 1.98$ excess to $2.25\times$ ($+22.5\%$ at $\mu_L = 1.995$, projecting $|\mu_L - 2| \le 0.004$), while higher-$Z_1Z_2$ fuels magnify fractional deviations via $\Delta\ln\sigma_{\mu_L} \propto B_G \propto Z_1Z_2\sqrt{\mu}$, raising a $\mu_L = 1.98$ shift at $10\,\mathrm{keV}$ from $+12.2\%$ in $d+d$ to $+28.6\%$ in $d+{}^3\mathrm{He}$ and $+73.2\%$ in $p+{}^{11}\mathrm{B}$ ($3.99\times$ at $\mu_L = 1.95$; Fig.~\ref{fig:bridge}b). Down at molecular $\mathrm{D}_2$ ($31.38\,\mathrm{eV}$, $\tau_2 = 177.2$), $\mu_L = 1.98$ already inflates fusion rates by $1.18\times 10^3\times$; conversely, mimicking the $+23.3$-decade solid-state unloading gain over $55\,\mathrm{eV}$ bulk $\mathrm{PdD}_{0.8}$ through fractional tunnelling without $223\,\mathrm{eV}$ mechanical transients would require $\mu_L = 1.760$, overshooting $2\,\mathrm{keV}$ accelerator $d+d$ data by $180\times$ ($13.4\times$ at $5\,\mathrm{keV}$). Together with two-body Green's-function derivations of off-shell collisional $1/p^8$ Coulomb momentum wings\cite{r36} and proofs that they cancel in thermal equilibrium\cite{r37,r38} while position-space fractional Laplacians ($\mu_L < 2$) violate local probability-current continuity, sub-barrier fusion confirms standard $\mu_L = 2$ quantum mechanics across all six experimental protocols (Table~\ref{tab:protocols}).
\par}

\vspace{8pt}
\noindent{\color{natblue}\rule{\columnwidth}{0.8pt}}\\[4pt]
\noindent{\sffamily\bfseries\fontsize{11.0}{13.0}\selectfont\color{natblue} Methods}\par\vspace{2pt}
{\fontsize{9.1}{11.0}\selectfont
\sloppy\methsubhead{CODATA constants and nuclear contact evaluation}
All values in Figs.~\ref{fig:universal}--\ref{fig:bridge} and Supplementary Table~\ref{tab:s1} use CODATA constants $\hbar c = 197.3269804\,\mathrm{MeV\,fm}$, $\alpha_{\mathrm{em}}^{-1} = 137.035999084$, $\hbar = 6.582119569\times 10^{-16}\,\mathrm{eV\,s}$, $1\,\mathrm{u} = 931.49410242\,\mathrm{MeV}/c^2$, and bare nuclear rest energies $m_pc^2 = 938.272088\,\mathrm{MeV}$, $m_dc^2 = 1875.612943\,\mathrm{MeV}$, $m_tc^2 = 2808.921133\,\mathrm{MeV}$, $m_{^3\mathrm{He}}c^2 = 2808.391607\,\mathrm{MeV}$, $m_{^{11}\mathrm{B}}c^2 = 10252.548\,\mathrm{MeV}$, $m_{^{14}\mathrm{N}}c^2 = 13040.204\,\mathrm{MeV}$, and $m_{^{12}\mathrm{C}}c^2 = 11174.863\,\mathrm{MeV}$. Zero-energy $S(0)$ inputs come from Solar Fusion~II\cite{r4}, Bosch--Hale\cite{r19}, Nevins--Swain\cite{r24}, and Gasques et al.\cite{r10}. Bound-state Coulomb wavefunction matching and sixth-order Maxwellian saddle expansions (adaptive Gauss--Kronrod tolerances $\mathrm{rtol} = 10^{-12}$, $\mathrm{atol} = 10^{-14}$) are derived in Supplementary Note~\ref{sec:sn1}.

\methsubhead{Lane--Thomas R-matrix, WKB stiffness and ZBL kinematics}
Single-level $s$-wave Lane--Thomas parameters\cite{r22,r23} using exact Coulomb Bessel shift functions $S_{\mathrm{C}}(E)$ with boundary condition $B_c = S_{\mathrm{C}}(0)$ are tabulated in Supplementary Note~\ref{sec:sn2} and Supplementary Table~\ref{tab:s2}: for D--T ($g_J = 2/3$, $a = 5.5\,\mathrm{fm}$), $E_\lambda = 427.0\,\mathrm{keV}$, $\gamma_{\mathrm{in}}^2 = 1,582.2\,\mathrm{keV}$, $\Gamma_{\mathrm{out}} = 333.6\,\mathrm{keV}$ ($2.96\%$ r.m.s.\ over $1\text{--}300\,\mathrm{keV}$); for D--$^3$He ($g_J = 2/3$, $a = 5.0\,\mathrm{fm}$), $E_\lambda = 345.3\,\mathrm{keV}$, $\gamma_{\mathrm{in}}^2 = 168.2\,\mathrm{keV}$, $\Gamma_{\mathrm{out}} = 259.9\,\mathrm{keV}$ ($5.06\%$ r.m.s.\ over $5\text{--}500\,\mathrm{keV}$). Real-energy WKB barrier stiffness $E_{\mathrm{stiff}} = 2E_{\mathrm{eff}}/\tau_{\mathrm{lat}}$, $80\text{--}400\,\mathrm{K}$ Planck optical-phonon susceptibility, and $p+d / d+d$ radiative crossovers are derived in Supplementary Note~\ref{sec:sn3}. Three-body $\mathrm{D}_3^+$ rebound yields in fcc $\mathrm{PdD}_x$ ($a = 4.03\,\text{\AA}$) and $\mathrm{TiD}_2$ were evaluated with symplectic 3D Velocity-Verlet ZBL\cite{r26} ensembles ($2\times 10^5$ to $10^6$ trajectories per energy, $\Delta t = 0.015\,\mathrm{fs}$, $|\Delta E/E| \le 1.9\times 10^{-6}$; Supplementary Note~\ref{sec:sn4}).

\IfFileExists{balance.sty}{\balance}{}
\methsubhead{Stopping integrals, Riesz dispersion and double-ratio calibration}
Closed-form lab-energy Lindhard\cite{r30}, harmonic Lindhard--Bethe Bragg, and Chandrasekhar--Spitzer\cite{r31,r32} beam-target gain integrals ($\ln\Lambda_C = 15$, $T_i = T_e$) are derived in Supplementary Note~\ref{sec:sn4}. Exact Beta-function integration of the Riesz fractional-Laplacian WKB action\cite{r35}, the smooth $L^4$ thermal bridge in Fig.~\ref{fig:bridge}a, multi-fuel charge amplification, and the four-channel \emph{in situ} ratiometric calibration observable $\mathcal{R}_{\mathrm{cal}}$ for Table~\ref{tab:protocols} are detailed in Supplementary Note~\ref{sec:sn5}.

\widowpenalty=10000\clubpenalty=10000
{\sloppy\backsubhead{Data availability}Evaluated nuclear datasets analysed here are publicly available from IAEA Nuclear Data Services (ENDF/B-VIII.0 and EXFOR), Solar Fusion~II\cite{r4}, and Bosch--Hale\cite{r19}, with all parameters compiled in Table~\ref{tab:protocols} and Supplementary Tables~\ref{tab:s1}--\ref{tab:s2}. Reconciled benchmark files (\texttt{universal\_\allowbreak{}contact\_\allowbreak{}law\_\allowbreak{}results.json} and \texttt{quantum\_\allowbreak{}contact\_\allowbreak{}law\_\allowbreak{}benchmarks.csv}) are available from the author upon request.\par}

{\sloppy\backsubhead{Code availability}Self-contained Python (\texttt{verify\_\allowbreak{}contact\_\allowbreak{}law.py}, \texttt{generate\_\allowbreak{}figures.py}) and Wolfram Mathematica (\texttt{ContactLaw\_\allowbreak{}Main\_\allowbreak{}Verification.wl}, \texttt{ContactLaw\_\allowbreak{}SI\_\allowbreak{}Verification.wl}, and accompanying \texttt{.nb} notebooks) verification and vector-figure scripts reproducing all tabulated data, Figs.~\ref{fig:universal}--\ref{fig:bridge}, and Supplementary Figs.~\ref{fig:s1}--\ref{fig:s2} are available from the author upon request.\par}

\backsubhead{Acknowledgements}M.C.L. thanks colleagues at Wolfson College, University of Oxford, for discussions on strong-field plasma kinetics and sub-barrier nuclear scattering.

\backsubhead{Author contributions}M.C.L. conceived the universal partial-wave contact law, performed the Lane--Thomas, lattice-stiffness, stopping-theorem, ZBL rebound and Riesz fractional-Laplacian calculations, created the figures and wrote the paper.

\backsubhead{Competing interests}M.C.L. is the sole inventor on United States Provisional Patent Application Nos.~64/215,456, 64/215,460 and 64/215,461 (filed 9 December 2026) and 64/218,524 (filed 12 December 2026) covering fast-ignition targets and sub-kiloelectronvolt nuclear diagnostic and calibration apparatuses.
\par}
\clearpage
\IfFileExists{balance.sty}{\nobalance}{}
\newgeometry{top=15.5mm,bottom=15.5mm,left=17.5mm,right=17.5mm,headheight=14pt}
\onecolumn
\setcounter{page}{1}
\setcounter{section}{0}
\setcounter{suppnote}{0}
\setcounter{equation}{0}
\setcounter{figure}{0}
\setcounter{table}{0}
\renewcommand{\thepage}{S\arabic{page}}
\renewcommand{\theequation}{S\arabic{equation}}
\renewcommand{\theHequation}{S.\arabic{equation}}
\renewcommand{\figurename}{Supplementary Fig.}
\renewcommand{\thefigure}{\arabic{figure}}
\renewcommand{\theHfigure}{S.\arabic{figure}}
\renewcommand{\tablename}{Supplementary Table}
\renewcommand{\thetable}{\arabic{table}}
\renewcommand{\theHtable}{S.\arabic{table}}
\captionsetup{font=sifont,labelfont={bf},labelsep=colon,skip=5pt}
\hypersetup{linkcolor=accent,citecolor=accent,urlcolor=accent}
\pagestyle{fancy}
\fancyhf{}
\fancyhead[L]{\sffamily\fontsize{8.0}{9.6}\selectfont\color{natgray} Preprint \textbar\ Supplementary Information}
\fancyhead[R]{\sffamily\fontsize{8.0}{9.6}\selectfont\color{natgray}\thepage}
\renewcommand{\headrulewidth}{0.35pt}
\begingroup
\fontsize{10.0}{12.24}\selectfont
\renewcommand{\topfraction}{0.92}
\renewcommand{\bottomfraction}{0.88}
\renewcommand{\textfraction}{0.06}
\renewcommand{\floatpagefraction}{0.88}
\setlength{\floatsep}{7pt plus 2pt minus 2pt}
\setlength{\textfloatsep}{8pt plus 2pt minus 2pt}
\setlength{\intextsep}{7pt plus 2pt minus 2pt}
\setlength{\abovedisplayskip}{5.5pt plus 1.2pt minus 1.0pt}
\setlength{\belowdisplayskip}{5.5pt plus 1.2pt minus 1.0pt}
\setlength{\parindent}{0pt}
\setlength{\parskip}{3.6pt plus 0.6pt minus 0.5pt}
\setlength{\emergencystretch}{2.0em}
\begin{center}
  {\sffamily\bfseries\fontsize{14.4}{17.6}\selectfont Supplementary Information for ``One quantum contact law unifies lattice and plasma fusion''\par}
  \vspace{5pt}
  {\fontsize{10.2}{12.4}\selectfont M.~C.~Levy\textsuperscript{1,*}\par}
  \vspace{2pt}
  {\fontsize{9.0}{11.0}\selectfont\itshape \textsuperscript{1}Wolfson College, University of Oxford, Linton Road, Oxford OX2 6UD, UK\par}
  {\fontsize{9.0}{11.0}\selectfont *Electronic address: \href{mailto:matthew.levy@wolfson.ox.ac.uk}{matthew.levy@wolfson.ox.ac.uk}\par}
  \vspace{4pt}
  {\color{accent}\rule{\textwidth}{0.9pt}}
\end{center}

\suppsec{Partial-Wave $1/E$ Flux Cancellation, Coulomb Bound-State Matching and Saddle Series}\label{sec:sn1}
For two nuclei of bare masses $m_1$ and $m_2$, charges $Z_1e$ and $Z_2e$, reduced mass $\mu = m_1m_2/(m_1+m_2)$, nuclear spins $I_1$ and $I_2$, and centre-of-mass kinetic energy $E = \hbar^2k^2/(2\mu)$, partial-wave decomposition of an incoming Coulomb-distorted wave gives the exact spin-averaged $\ell = 0$ inelastic cross section
\begin{equation}
\sigma_0(E) = \frac{\pi}{k^2}\,P_0(E) = \frac{\pi\hbar^2}{2\mu E}\,(1+\delta_{12})\sum_J g_J\bigl(1 - |\eta_{0,J}(E)|^2\bigr),
\label{eq:s_sigma0}
\end{equation}
where $g_J = (2J+1)/[(2I_1+1)(2I_2+1)]$ and $\delta_{12} = 1$ for identical nuclei ($\delta_{12} = 0$ otherwise). Equating equation~\eqref{eq:s_sigma0} to the astrophysical parameterization $\sigma(E) = [S(E)/E]\exp(-2\pi\eta_G)$ with Sommerfeld parameter $\eta_G = Z_1Z_2\alpha_{\mathrm{em}}\sqrt{\mu c^2/(2E)} = B_G/(2\pi\sqrt{E})$ as $E \to 0$ cancels $1/E$ identically, isolating the intrinsic dimensionless nuclear contact strength
\begin{equation}
P_S(0) \equiv \frac{2\mu S(0)}{\pi\hbar^2} = \frac{2(\mu c^2)S(0)}{\pi(\hbar c)^2},
\label{eq:s_ps0}
\end{equation}
where $1\,\mathrm{keV\,b} = 0.1\,\mathrm{MeV\,fm^2}$ and $\hbar c = 197.3269804\,\mathrm{MeV\,fm}$. All analytical scaling dependencies and CODATA bare-nuclear-mass evaluations of $P_S(0)$, $\log_{10}P_S(0)$, $\tau_{\mathrm{lat}}$, $E_{\mathrm{stiff}}$, and $\tau_{\mathrm{pl}}$ corresponding to Main Text Fig.~\ref{fig:unitarity}a are compiled in Supplementary Table~\ref{tab:s1}.

To establish exact prefactor unity for localized bound cages, consider a normalized three-dimensional $s$-wave bound orbital $\psi(r) = u(r)/(\sqrt{4\pi}\,r)$ ($\int_0^\infty |u(r)|^2\,dr = 1$) vibrating radially at optical attempt frequency $\nu_{\mathrm{opt}}$ with classical outer turning energy $E_{\mathrm{eff}} = E_{\mathrm{cm}} + U_e$ ($k_{\mathrm{eff}} = \sqrt{2\mu E_{\mathrm{eff}}}/\hbar$, $v_{\mathrm{eff}} = \hbar k_{\mathrm{eff}}/\mu$). Inside the classical turning radius, WKB normalization with incoming radial probability current $J_{\mathrm{in}} = \nu_{\mathrm{opt}}$ matches smoothly onto the regular Coulomb function $F_0(\eta_G, k_{\mathrm{eff}}r) \to C_0(\eta_G)k_{\mathrm{eff}}r$ as $r \to 0$, where $C_0^2(\eta_G) = 2\pi\eta_G/(e^{2\pi\eta_G} - 1) \simeq 2\pi\eta_G e^{-2\pi\eta_G}$ for $2\pi\eta_G = B_G/\sqrt{E_{\mathrm{eff}}} \gg 1$. Evaluating the contact density gives
\begin{equation}
|\psi(0)|^2 = \frac{\nu_{\mathrm{opt}}}{v_{\mathrm{eff}}}\,\frac{k_{\mathrm{eff}}^2}{\pi}\,C_0^2(\eta_G) = \nu_{\mathrm{opt}}\,\frac{2\mu E_{\mathrm{eff}}}{\pi\hbar^2 v_{\mathrm{eff}}}\,C_0^2(\eta_G).
\label{eq:s_psi0}
\end{equation}
Multiplying equation~\eqref{eq:s_psi0} by the Jackson / Koonin--Nauenberg nuclear reaction constant $A \equiv \lim_{v\to 0}[v\sigma(E)/C_0^2(\eta_G)] = [v_{\mathrm{eff}}S(0)/E_{\mathrm{eff}}][e^{-2\pi\eta_G}/C_0^2(\eta_G)]$ cancels $v_{\mathrm{eff}}$, $E_{\mathrm{eff}}$, and $C_0^2(\eta_G)$ identically:
\begin{equation}
\Lambda_{\mathrm{lat}} = A|\psi(0)|^2 = \nu_{\mathrm{opt}}\,\frac{2\mu S(0)}{\pi\hbar^2}\,\exp\left(-\frac{B_G}{\sqrt{E_{\mathrm{eff}}}}\right) \equiv \nu_{\mathrm{opt}}\,P_S(0)\exp(-\tau_{\mathrm{lat}}).
\label{eq:s_bound_unity}
\end{equation}

For a three-dimensional Maxwell--Boltzmann plasma of target density $n$ and temperature $T$, the per-ion reaction rate for constant $S(0)$ is $\Lambda_{\mathrm{pl}} = n\langle\sigma v\rangle = n\sqrt{8/(\pi\mu)}(k_BT)^{-3/2}S(0)\int_0^\infty e^{-\Phi(E)}\,dE$, where $\Phi(E) = E/(k_BT) + B_G/\sqrt{E}$. Minimizing $\Phi'(E_0) = 1/(k_BT) - B_G/(2E_0^{3/2}) = 0$ fixes the Gamow peak $E_0 = (B_G k_BT/2)^{2/3}$ and saddle action $\tau_{\mathrm{pl}} \equiv \Phi(E_0) = 3E_0/(k_BT) = 3[B_G^2/(4k_BT)]^{1/3}$. Setting $E = E_0(1+\delta)$ expands the exponent to sixth order as
\begin{equation}
\Phi\bigl(E_0(1+\delta)\bigr) - \tau_{\mathrm{pl}} = \tau_{\mathrm{pl}}\left(\frac{1}{4}\delta^2 - \frac{5}{24}\delta^3 + \frac{35}{192}\delta^4 - \frac{21}{128}\delta^5 + \frac{77}{512}\delta^6 - \mathcal{O}(\delta^7)\right).
\label{eq:s_taylor}
\end{equation}
Expanding the anharmonic remainder around the Gaussian core $e^{-\tau_{\mathrm{pl}}\delta^2/4}$ (variance $\sigma^2 = 2/\tau_{\mathrm{pl}}$) and integrating the exact Gaussian moments $\langle\delta^4\rangle = 12/\tau_{\mathrm{pl}}^2$ and $\langle\delta^6\rangle = 120/\tau_{\mathrm{pl}}^3$ yields the first-order correction $+5/(12\tau_{\mathrm{pl}})$, while retaining the expansion terms through $\delta^6$ (integrating even moments through $\langle\delta^{12}\rangle$) yields the exact second-order Stirling--Laplace term $-35/(288\tau_{\mathrm{pl}}^2)$, giving $\int_0^\infty e^{-\Phi(E)}\,dE = 2E_0\sqrt{\pi/\tau_{\mathrm{pl}}}\,e^{-\tau_{\mathrm{pl}}}[1 + 5/(12\tau_{\mathrm{pl}}) - 35/(288\tau_{\mathrm{pl}}^2)]$. Expressing $S(0) = [\pi\hbar^2/(2\mu)]P_S(0)$ and $\lambda_T = h/\sqrt{2\pi\mu k_BT}$ yields $\Lambda_{\mathrm{pl}} = \nu_{\mathrm{pl}}P_S(0)\exp(-\tau_{\mathrm{pl}})$ with
\begin{equation}
\nu_{\mathrm{pl}} = n\lambda_T^3\frac{k_BT}{h}\frac{2}{3}\sqrt{\pi\tau_{\mathrm{pl}}}\left(1 + \frac{5}{12\tau_{\mathrm{pl}}} - \frac{35}{288\tau_{\mathrm{pl}}^2}\right),
\label{eq:s_nupl}
\end{equation}
separating extrinsic phase-space occupancy $n\lambda_T^3$ inside $\nu_{\mathrm{pl}}$ from the intrinsic pair factor $P_S(0)\exp(-\tau_{\mathrm{pl}})$ and achieving $\le 0.143\%$ maximum error at first order and $\le 0.0092\%$ at second order across $k_BT \in [0.2, 10]\,\mathrm{keV}$ (Supplementary Fig.~\ref{fig:s1}a,b).

\begin{figure}[!htbp]
\centering
\includegraphics[width=0.92\textwidth]{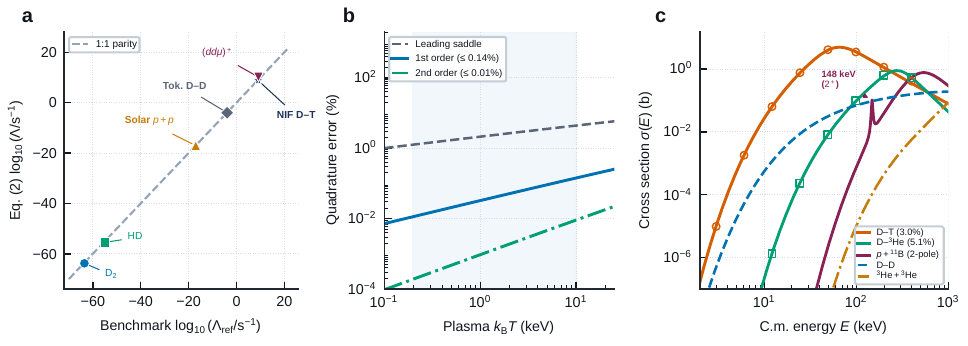}
\caption{\textbf{Multi-decade benchmark parity, fourth-order saddle quadrature precision and five-fuel physical cross sections.} \textbf{a}, Dynamically evaluated contact-law rates [Main Text equation~\eqref{eq:ratelaw}] versus six independent published benchmarks spanning 74 decades ($\mathrm{D}_2$, $\mathrm{HD}$, solar $p+p$ at $1.35\,\mathrm{keV}$ and $6\times 10^{25}\,\mathrm{cm}^{-3}$, tokamak D--D at $10\,\mathrm{keV}$ and $10^{14}\,\mathrm{cm}^{-3}$, NIF D--T at $10\,\mathrm{keV}$ and $10^{25}\,\mathrm{cm}^{-3}$, and three-body $(dd\mu)^+$ $J=0$). \textbf{b}, Relative quadrature error of equation~\eqref{eq:s_nupl} across $0.1\text{--}25\,\mathrm{keV}$. \textbf{c}, Zoomed five-fuel reaction cross sections $\sigma(E)$ ($2\text{--}1,000\,\mathrm{keV}$, $10^{-7}\text{--}15\,\mathrm{b}$) accompanying the spectroscopic resonance plot $S(E)/S(0)$ in Main Text Fig.~\ref{fig:unitarity}b.}
\label{fig:s1}
\end{figure}

\begin{table}[!htbp]
\caption{\textbf{Analytical scaling laws and CODATA bare-nuclear-mass evaluations of $P_S(0)$, $\log_{10}P_S(0)$, $\tau_{\mathrm{lat}}$, $E_{\mathrm{stiff}}$, and $\tau_{\mathrm{pl}}$ across canonical nuclear reactions.} Top: explicit scaling dependencies on charge product $Z_1Z_2$, bare reduced mass $\mu$, turning-point energy $E_{\mathrm{eff}} = E_{\mathrm{cm}} + U_e$, bath temperature $T$, and Riesz index $\mu_L$. Bottom: evaluated parameters corresponding to Main Text Fig.~\ref{fig:unitarity}a.}
\label{tab:s1}
\smallskip
{\fontsize{8.0}{9.8}\selectfont
\setlength{\tabcolsep}{4.3pt}
\resizebox{\textwidth}{!}{\begin{tabular}{lccccccccc}
\toprule
\multicolumn{10}{l}{\textbf{Analytical scaling dependencies of the unified contact law} $\Lambda = \nu_{\mathrm{att}}P_S(0)\exp(-\tau)$} \\
\midrule
\multicolumn{5}{l}{$P_S(0) = \dfrac{2\mu S(0)}{\pi\hbar^2} \propto \mu S(0)$;\quad $B_G = \pi Z_1Z_2\alpha_{\mathrm{em}}\sqrt{2\mu c^2} \propto (Z_1Z_2)\mu^{1/2}$} &
\multicolumn{5}{l}{$\tau_{\mathrm{lat}}(E_{\mathrm{eff}}) = B_G E_{\mathrm{eff}}^{-1/2}$;\quad $E_{\mathrm{stiff}} = \Bigl(-\dfrac{\partial\tau_{\mathrm{lat}}}{\partial E_{\mathrm{eff}}}\Bigr)^{-1} = \dfrac{2E_{\mathrm{eff}}^{3/2}}{B_G} \propto (Z_1Z_2)^{-1}\mu^{-1/2}E_{\mathrm{eff}}^{3/2}$} \\
\multicolumn{5}{l}{$\tau_{\mathrm{pl}}(T) = 3\Bigl(\dfrac{B_G^2}{4k_BT}\Bigr)^{1/3} \propto (Z_1Z_2)^{2/3}\mu^{1/3}T^{-1/3}$} &
\multicolumn{5}{l}{$\tau_{\mu_L}(E) = \dfrac{2\alpha_C}{D_{\mu_L}^{1/\mu_L}\hbar}\dfrac{\pi/\mu_L}{\sin(\pi/\mu_L)}E^{-(\mu_L-1)/\mu_L}$;\quad $E_0(T) \propto T^{\mu_L/(2\mu_L-1)}$} \\
\midrule
Reaction & $Z_1Z_2$ & $\mu$ (u) & $S(0)$ ($\mathrm{keV\,b}$) & $B_G$ ($\mathrm{keV^{1/2}}$) & $P_S(0)$ & $\log_{10}P_S(0)$ & $\tau_{\mathrm{lat}}$ ($31.4\,\mathrm{eV} / 1\,\mathrm{keV}$) & $E_{\mathrm{stiff}}$ ($1\,\mathrm{keV}$, eV) & $\tau_{\mathrm{pl}}$ / $\log_{10}\mathrm{e}^{-\tau_{\mathrm{pl}}}$ ($10\,\mathrm{keV}$) \\
\midrule
$p + p \to d + e^+ + \nu_e$ & $1$ & $0.5036$ & $4.01\times 10^{-22}$ & $22.21$ & $3.08\times 10^{-25}$ & $-24.51$ & $125.4\;/\;22.21$ & $90.1$ & $6.93\;/\;-3.01$ \\
$p + d \to {}^3\mathrm{He} + \gamma$ & $1$ & $0.6714$ & $2.14\times 10^{-4}$ & $25.64$ & $2.19\times 10^{-7}$ & $-6.66$ & $144.7\;/\;25.64$ & $78.0$ & $7.63\;/\;-3.31$ \\
$d(d,n){}^3\mathrm{He}$ & $1$ & $1.0068$ & $53.70$ & $31.40$ & $0.08234$ & $-1.08$ & $177.2\;/\;31.40$ & $63.7$ & $8.73\;/\;-3.79$ \\
$d(d,p)t$ & $1$ & $1.0068$ & $55.58$ & $31.40$ & $0.08521$ & $-1.07$ & $177.2\;/\;31.40$ & $63.7$ & $8.73\;/\;-3.79$ \\
$d + d$ total ($n+{}^3\mathrm{He},\,p+t$) & $1$ & $1.0068$ & $109.3$ & $31.40$ & $0.1676$ & $-0.78$ & $177.2\;/\;31.40$ & $63.7$ & $8.73\;/\;-3.79$ \\
$d + t \to \alpha + n$ & $1$ & $1.2074$ & $1.172\times 10^4$ & $34.38$ & $21.54$ & $+1.33$ & $194.1\;/\;34.38$ & $58.2$ & $9.28\;/\;-4.03$ \\
$d + {}^3\mathrm{He} \to \alpha + p$ & $2$ & $1.2073$ & $5.75\times 10^3$ & $68.76$ & $10.57$ & $+1.02$ & $388.2\;/\;68.76$ & $29.1$ & $14.72\;/\;-6.39$ \\
${}^3\mathrm{He} + {}^3\mathrm{He} \to \alpha + 2p$ & $4$ & $1.5075$ & $5.21\times 10^3$ & $153.68$ & $11.96$ & $+1.08$ & $867.5\;/\;153.68$ & $13.0$ & $25.17\;/\;-10.93$ \\
$p + {}^{11}\mathrm{B} \to 3\alpha$ & $5$ & $0.9228$ & $1.95\times 10^5$ & $150.30$ & $274.1$ & $+2.44$ & $848.4\;/\;150.30$ & $13.3$ & $24.80\;/\;-10.77$ \\
$p + {}^{14}\mathrm{N} \to {}^{15}\mathrm{O} + \gamma$ & $7$ & $0.9397$ & $1.66$ & $212.33$ & $2.38\times 10^{-3}$ & $-2.62$ & $1198.6\;/\;212.33$ & $9.4$ & $31.22\;/\;-13.56$ \\
$^{12}\mathrm{C} + {}^{12}\mathrm{C}$ (pycnonuclear) & $36$ & $5.9984$ & $1.6\times 10^{16}$ & $2758.9$ & $1.46\times 10^{14}$ & $+14.16$ & $1.56\times 10^4\;/\;2758.9$ & $0.72$ & $172.6\;/\;-74.94$ \\
\bottomrule
\end{tabular}}}
\end{table}

\suppsec{Exact Single-Level Lane--Thomas $R$-Matrix with Coulomb Shift $B_c = S_{\mathrm{C}}(0)$}\label{sec:sn2}
For isolated $s$-wave ($\ell = 0$) compound resonances ($^5\mathrm{He}^*\,3/2^+$ in D--T and $^5\mathrm{Li}^*\,3/2^+$ in D--$^3$He), let $a$ denote the channel radius, $\rho = ka$ the dimensionless wave number, and $F_0(\eta_G,\rho)$, $G_0(\eta_G,\rho)$ the regular and irregular Coulomb functions. The exact $\ell = 0$ Coulomb penetrability and shift function at radius $a$ are
\begin{equation}
P_{\mathrm{C}}(E) = \frac{\rho}{F_0^2(\eta_G,\rho) + G_0^2(\eta_G,\rho)}, \qquad S_{\mathrm{C}}(E) = \rho\,\frac{F_0(\eta_G,\rho)F_0'(\eta_G,\rho) + G_0(\eta_G,\rho)G_0'(\eta_G,\rho)}{F_0^2(\eta_G,\rho) + G_0^2(\eta_G,\rho)}.
\label{eq:s_coul_ps}
\end{equation}
As $E \to 0$ with $x_0 \equiv 2\sqrt{2Z_1Z_2\alpha_{\mathrm{em}}\mu c^2 a/(\hbar c)}$ fixed, Bessel asymptotics give $P_{\mathrm{C}}(E) \to C_0 e^{-B_G/\sqrt{E}}$ with $C_0 = \pi/[4 K_1^2(x_0)]$, normalized penetrability ratio $\tilde{P}_{\mathrm{C}}(E) \equiv [P_{\mathrm{C}}(E)/C_0]e^{+B_G/\sqrt{E}} \to 1$, and exact zero-energy logarithmic derivative $S_{\mathrm{C}}(0) = -\frac{1}{2}x_0 K_0(x_0)/K_1(x_0)$. Choosing the natural threshold boundary constant $B_c = S_{\mathrm{C}}(0)$ enforces $\Delta(E) = -\gamma_{\mathrm{in}}^2[S_{\mathrm{C}}(E) - B_c] \to 0$ identically at $E = 0$, where $\gamma_{\mathrm{in}}^2$ is the reduced entrance width and $\Gamma_{\mathrm{in}}(E) = 2P_{\mathrm{C}}(E)\gamma_{\mathrm{in}}^2$. With formal level energy $E_\lambda$, constant exothermic exit width $\Gamma_{\mathrm{out}}$, total width $\Gamma_{\mathrm{tot}}(E) = \Gamma_{\mathrm{in}}(E) + \Gamma_{\mathrm{out}}$, and $N_0 \equiv 1 + [\Gamma_{\mathrm{out}}/(2E_\lambda)]^2$, the single-level Lane--Thomas transmission
\begin{equation}
\mathcal{T}(E) = g_J\,\frac{\Gamma_{\mathrm{in}}(E)\,\Gamma_{\mathrm{out}}}{\bigl[E - E_\lambda - \Delta(E)\bigr]^2 + \Gamma_{\mathrm{tot}}(E)^2/4} = \frac{P_S(0)\,N_0\,\tilde{P}_{\mathrm{C}}(E)\,e^{-B_G/\sqrt{E}}}{\bigl[1 - (E - \Delta(E))/E_\lambda\bigr]^2 + \bigl[\Gamma_{\mathrm{tot}}(E)/(2E_\lambda)\bigr]^2} \le g_J
\label{eq:s_lt}
\end{equation}
fixes $P_S(0) = 2g_J C_0\gamma_{\mathrm{in}}^2\Gamma_{\mathrm{out}}/(E_\lambda^2 N_0)$ and satisfies $\mathcal{T}(E) \le g_J$ analytically via $4\Gamma_{\mathrm{in}}\Gamma_{\mathrm{out}} \le (\Gamma_{\mathrm{in}}+\Gamma_{\mathrm{out}})^2$ (Main Text Fig.~\ref{fig:unitarity}b inset, Supplementary Fig.~\ref{fig:s1}c, and Supplementary Table~\ref{tab:s2}). For $p+{}^{11}\mathrm{B}$, summing the broad $\ell = 0$ ($2^-$, $620\,\mathrm{keV}$, $\Gamma_{\mathrm{out}} = 750\,\mathrm{keV}$, $g_J = 5/8$, saturating $s$-wave unitarity at $0.72\,\mathrm{b}$) and narrow $\ell = 1$ ($2^+$, $148\,\mathrm{keV}$, $\Gamma = 4.7\,\mathrm{keV}$) poles reproduces the evaluated low-energy resonance spectrum.

\begin{table}[!htbp]
\caption{\textbf{Exact single-level $s$-wave Lane--Thomas $R$-matrix parameters ($B_c = S_{\mathrm{C}}(0)$) and Bosch--Hale validation residuals.} The three-parameter single-level fits yield implied $P_S(0) = 22.21$ (D--T) and $10.76$ (D--$^3$He), differing by $+3.1\%$ and $+1.8\%$ from Supplementary Table~\ref{tab:s1}'s Bosch--Hale $S(0)$ limits because Main Text Fig.~\ref{fig:unitarity}b evaluates the fitted single-level parameters.}
\label{tab:s2}
\smallskip
{\fontsize{8.0}{9.8}\selectfont
\begin{tabularx}{\textwidth}{lccccccccX}
\toprule
Fuel & Resonance & $g_J$ & $a$ (fm) & $E_\lambda$ (keV) & $\gamma_{\mathrm{in}}^2$ (keV) & $\Gamma_{\mathrm{out}}$ (keV) & Implied $P_S(0)$ & $\max(\mathcal{T}/g_J)$ & Bosch--Hale Fit Window \& r.m.s. \\
\midrule
$d + t$ & $^5\mathrm{He}^*(3/2^+)$ & $2/3$ & $5.5$ & $427.0$ & $1582.2$ & $333.6$ & $22.21$ & $0.999$ & $1\text{--}300\,\mathrm{keV}$: $2.96\%$ r.m.s. \\
$d + {}^3\mathrm{He}$ & $^5\mathrm{Li}^*(3/2^+)$ & $2/3$ & $5.0$ & $345.3$ & $168.2$ & $259.9$ & $10.76$ & $0.720$ & $5\text{--}500\,\mathrm{keV}$: $5.06\%$ r.m.s. \\
\bottomrule
\end{tabularx}}
\end{table}

\suppsec{Intrinsic WKB Barrier Stiffness, Phonon Susceptibility and $p+d$ Crossover}\label{sec:sn3}
Differentiating $\tau_{\mathrm{lat}}(E_{\mathrm{eff}}) = B_G/\sqrt{E_{\mathrm{eff}}}$ directly in real collision energy yields $\partial\tau_{\mathrm{lat}}/\partial E_{\mathrm{eff}} = -B_G/(2E_{\mathrm{eff}}^{3/2}) = -\tau_{\mathrm{lat}}/(2E_{\mathrm{eff}}) \equiv -1/E_{\mathrm{stiff}}(E_{\mathrm{eff}})$. A small change $\delta E_{\mathrm{eff}}$ in effective turning-point energy shifts $\Lambda_{\mathrm{lat}} = \nu_{\mathrm{opt}}P_S(0)\exp(-\tau_{\mathrm{lat}})$ by
\begin{equation}
\frac{\delta\Lambda_{\mathrm{lat}}}{\Lambda_{\mathrm{lat}}} = -\delta\tau_{\mathrm{lat}} = \frac{\delta E_{\mathrm{eff}}}{E_{\mathrm{stiff}}} + \mathcal{O}\!\left[\left(\frac{\delta E_{\mathrm{eff}}}{E_{\mathrm{stiff}}}\right)^2\right].
\label{eq:s_stiff}
\end{equation}
For the $9.55\,\mathrm{THz}$ optical phonon of $\beta$-$\mathrm{PdD}_{0.8}$ ($h\nu_{\mathrm{opt}} = 39.5\,\mathrm{meV}$), warming from $80$ to $400\,\mathrm{K}$ increases the Planck oscillator mean energy $E_{\mathrm{osc}}(T) = \frac{1}{2}h\nu_{\mathrm{opt}}\coth[h\nu_{\mathrm{opt}}/(2k_BT)]$ from $19.88$ to $38.16\,\mathrm{meV}$ ($\delta E_{\mathrm{eff}} = 18.28\,\mathrm{meV}$). Against $E_{\mathrm{stiff}}(223\,\mathrm{eV}) = 6.708\,\mathrm{eV}$, equation~\eqref{eq:s_stiff} gives $\delta\Lambda_{\mathrm{lat}}/\Lambda_{\mathrm{lat}} = +0.273\%$ (Main Text Fig.~\ref{fig:rebound}a inset). Similarly, a coherent harmonic phonon drive $\delta E(t) = \delta E_0\cos(\omega_{\mathrm{opt}}t)$ ($\delta E_0 \ll E_{\mathrm{stiff}}$) has cycle-averaged rate ratio $\langle\exp[\delta E(t)/E_{\mathrm{stiff}}]\rangle_t = I_0(\delta E_0/E_{\mathrm{stiff}}) \simeq 1 + \frac{1}{4}(\delta E_0/E_{\mathrm{stiff}})^2$, giving $< 10^{-6}$ shift for millielectronvolt drives.

For isotopic mixtures containing protons and deuterons at common turning-point energy $E_{\mathrm{eff}}$, taking the ratio of equation~\eqref{eq:s_bound_unity} for $p+d \to {}^3\mathrm{He}+\gamma$ ($P_S^{pd} = 2.188\times 10^{-7}$, $B_G^{pd} = 25.64\,\mathrm{keV}^{1/2}$) to $d+d$ ($P_S^{dd} = 0.1676$, $B_G^{dd} = 31.40\,\mathrm{keV}^{1/2}$) yields $\Lambda_{pd}/\Lambda_{dd} = (P_S^{pd}/P_S^{dd})\exp[(B_G^{dd}-B_G^{pd})/\sqrt{E_{\mathrm{eff}}}]$, crossing unity at $E_{\mathrm{cross}}^{(1)} = 180.57\,\mathrm{eV}$ ($2.128\times$ at $162\,\mathrm{eV}$) and, including the $2\times$ combinatorial pair ratio $N_{pd}/N_{dd} = 2x_px_d/x_d^2 = 2$ in equimolar $\mathrm{PdH}_{0.4}\mathrm{D}_{0.4}$, at $E_{\mathrm{cross}}^{\mathrm{bulk}} = 200.56\,\mathrm{eV}$ ($4.257\times$ at $162\,\mathrm{eV}$; Main Text Fig.~\ref{fig:rebound}a).

\suppsec{Active-Defect Unloading Bursts, Three-Body ZBL Rebound and Stopping Integrals}\label{sec:sn4}
Partitioning mechanical strain energy during $\beta\to\alpha$ hydride phase unloading into a small active defect fraction $\eta_{\mathrm{neq}} \ll 1$ at energy $\omega_*$ above uniform Leggett--Baym bulk screening $E_{\mathrm{bulk}} = 55\,\mathrm{eV}$ ($\tau_{\mathrm{lat}} = 133.9$) yields a net active-to-bulk yield ratio
\begin{equation}
\frac{Y_{\mathrm{neq}}}{Y_{\mathrm{bulk}}} = \eta_{\mathrm{neq}}\,\frac{\nu_{\mathrm{neq}}}{\nu_{\mathrm{bulk}}}\,\exp\Bigl[B_G\bigl(E_{\mathrm{bulk}}^{-1/2} - \omega_*^{-1/2}\bigr)\Bigr],
\label{eq:s_schwinger}
\end{equation}
giving $\log_{10}(Y_{\mathrm{neq}}/Y_{\mathrm{bulk}}) = +23.27$ for $\omega_* = 223\,\mathrm{eV}$ and $+42.38$ for $\omega_* = 1.95\,\mathrm{keV}$ ($\mathrm{D}_3^+$ Pd rebound) at $\eta_{\mathrm{neq}} = 10^{-6}$ ($\nu_{\mathrm{neq}} \simeq \nu_{\mathrm{bulk}}$). Modelling discrete slip avalanches in a gating window $\Delta t = 10\,\mu\mathrm{s}$ as a compound-Poisson process $N = \sum_{k=1}^{K} m_k$ ($K \sim \mathrm{Poisson}(\lambda_a\Delta t)$, mean event multiplicity $\bar{m}_b = 43.3$) gives $F_{\mathrm{Fano}} \equiv \mathrm{Var}(N)/\langle N\rangle = \bar{m}_b + \mathrm{Var}(m_k)/\bar{m}_b$, which reduces to $1 + \bar{m}_b = 44.3$ under Poissonian burst multiplicity ($\mathrm{Var}(m_k) = \bar{m}_b$), versus $F_{\mathrm{Fano}} = 1.01$ for steady beam irradiation (Supplementary Fig.~\ref{fig:s2}b).

Static density-functional (DFT) electron screening ($U_e = 55\text{--}70\,\mathrm{eV}$) yields only $1.011\text{--}1.014\times$ at $E_{\mathrm{cm}} = 15\,\mathrm{keV}$ ($1.035\text{--}1.045\times$ at $E_{\mathrm{lab}} = 15\,\mathrm{keV}$, $E_{\mathrm{cm}} = 7.5\,\mathrm{keV}$) and $2.17\text{--}2.66\times$ at $E_{\mathrm{cm}} = 1\,\mathrm{keV}$; the $1.15 \pm 0.02\times$ yield increase reported at $15\,\mathrm{keV}$ c.m.\ by Chen et al.\ thus reflects \emph{in situ} electrochemical target-deuterium density loading ($n_D$) rather than static screening. Under $\mathrm{D}_3^+$ bombardment, an ideal $180^\circ$ head-on elastic rebound of a leading deuteron ($m_d$) off a host nucleus of mass $M$ into a co-moving sibling boosts $E_{\mathrm{cm}}$ up to $\omega_{\max}/E_{\mathrm{dir}} = [1 + (M-m_d)/(M+m_d)]^2 = 3.853\times$ in Pd ($3.684\times$ in Ti, $3.830\times$ in Zr, $3.920\times$ in Au; Supplementary Fig.~\ref{fig:s2}a), establishing an analytical kinematic ceiling $Y/Y_{\mathrm{bare}} = 1.62\times 10^{13}\times$ at $E_{\mathrm{cm}} = 0.25\,\mathrm{keV}$ for $U_e = 65\,\mathrm{eV}$ ($1.41\text{--}1.74\times 10^{13}\times$ for $U_e = 55\text{--}70\,\mathrm{eV}$; $6.19\times 10^{12}\times$ bare). Across impact-parameter sampling in $10^6$-trajectory symplectic 3D Velocity-Verlet ZBL Monte Carlo simulations, geometric attenuation reduces the ensemble-averaged $\mathrm{D}_3^+$ yield ratio at $0.25\,\mathrm{keV}$ to $9.32\times 10^6\times$ ($x = 1$) through $1.55\times 10^8\times$ ($x = 0.05$; Main Text Fig.~\ref{fig:rebound}b). Both bounds remain well below the $>10^{18}\times$ enhancement reported at $0.25\,\mathrm{keV}$ in PdD by Karahadian et al.\ using an ${\sim}85\%$ atomic $\mathrm{D}^+$ beam (with minority molecular components), making Wien-filter mass selection between $\mathrm{D}_1^+$, $\mathrm{D}_2^+$, and $\mathrm{D}_3^+$ a decisive experimental test.

\begin{figure}[!t]
\centering
\includegraphics[width=0.92\textwidth]{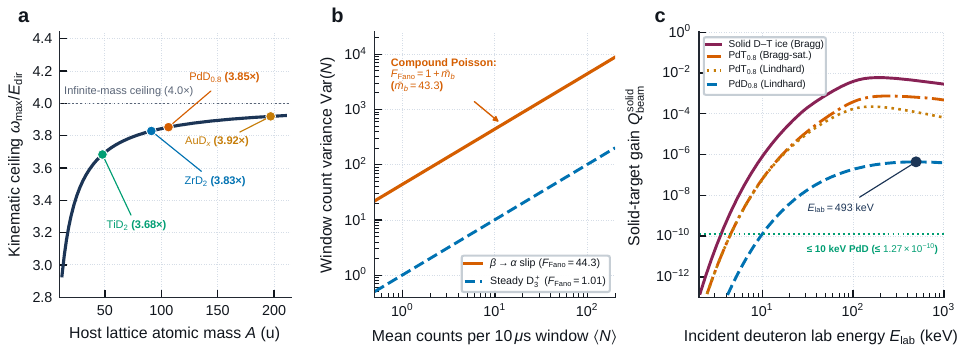}
\caption{\textbf{Three-body rebound ceiling, compound-Poisson burst variance and lab-energy solid stopping bounds.} \textbf{a}, Elastic $180^\circ$ rebound ceiling $\omega_{\max}/E_{\mathrm{dir}}$ versus host atomic mass $A$. \textbf{b}, Window count variance $\mathrm{Var}(N) = F_{\mathrm{Fano}}\langle N\rangle$ across $10\,\mu\mathrm{s}$ acoustic windows contrasting $\beta\to\alpha$ unloading avalanches ($F_{\mathrm{Fano}} = 44.3$) with steady $\mathrm{D}_3^+$ beams ($F_{\mathrm{Fano}} = 1.01$). \textbf{c}, Lab-energy solid-target gain $Q_{\mathrm{beam}}^{\mathrm{solid}}(E_{\mathrm{lab}})$ across $\mathrm{PdD}_{0.8}$, $\mathrm{PdT}_{0.8}$, and solid D--T ice.}
\label{fig:s2}
\end{figure}

In a degenerate solid ($T_e \ll T_F \approx 7\,\mathrm{eV}$ in $\beta$-$\mathrm{PdD}_{0.8}$, $a = 4.03\,\text{\AA}$, $n_D = 4.89\times 10^{22}\,\mathrm{cm}^{-3}$), Lindhard electronic stopping obeys $S_e^{\mathrm{deg}}(E_{\mathrm{lab}}) = \kappa_L\sqrt{E_{\mathrm{lab}}}$ ($\kappa_L = 0.348\,\mathrm{eV}^{1/2}\,\text{\AA}^{-1}$). Converting $\sigma(E_{\mathrm{cm}})$ explicitly to lab energy via $E_{\mathrm{cm}} = f_{\mathrm{cm}}E_{\mathrm{lab}}$ ($f_{\mathrm{cm}} = 1/2$ for D--D, $B_{G,\mathrm{lab}} = \sqrt{2}\,B_G$) yields an exact closed-form thick-target D--D gain integral:
\begin{equation}
Q_{\mathrm{beam}}^{\mathrm{solid}}(E_{\mathrm{lab},0}) = \frac{\mathcal{Q}_{\mathrm{fus}}n_D S(0)}{f_{\mathrm{cm}}\kappa_L E_{\mathrm{lab},0}}\int_0^{E_{\mathrm{lab},0}} E_{\mathrm{lab}}^{-3/2}e^{-B_{G,\mathrm{lab}}/\sqrt{E_{\mathrm{lab}}}}\,dE_{\mathrm{lab}} = \frac{2\mathcal{Q}_{\mathrm{fus}}n_D S(0)}{f_{\mathrm{cm}}\kappa_L B_{G,\mathrm{lab}}}\,\frac{e^{-B_{G,\mathrm{lab}}/\sqrt{E_{\mathrm{lab},0}}}}{E_{\mathrm{lab},0}}.
\label{eq:s_stopping}
\end{equation}
Equation~\eqref{eq:s_stopping} gives $Q_{\mathrm{beam}}^{\mathrm{solid}} = 8.31\times 10^{-23}$ at $E_{\mathrm{lab},0} = 1\,\mathrm{keV}$ (Lindhard range $R = 2\sqrt{E_{\mathrm{lab},0}}/\kappa_L = 18.2\,\mathrm{nm}$), $Q_{\mathrm{beam}}^{\mathrm{solid}} = 1.27\times 10^{-10}$ at $E_{\mathrm{lab},0} = 10\,\mathrm{keV}$ ($R = 57.5\,\mathrm{nm}$), and reaches a global constant-$S(0)$ Lindhard maximum $4.38\times 10^{-7}$ at $E_{\mathrm{lab},0} = B_{G,\mathrm{lab}}^2/4 = 492.9\,\mathrm{keV}$ (Main Text Fig.~\ref{fig:stopping} and Supplementary Fig.~\ref{fig:s2}c). Harmonic Lindhard--Bethe stopping ($I_{\mathrm{Pd}} = 470\,\mathrm{eV}$, $I_{\mathrm{H}_2} = 19.2\,\mathrm{eV}$) gives $100\,\mathrm{keV}$ D--T solid gains of $3.86\times 10^{-4}$ in $\beta$-$\mathrm{PdT}_{0.8}$ ($1.73\times 10^{-4}$ bare Lindhard) and $3.86\times 10^{-3}$ in solid D--T ice, whereas Chandrasekhar--Spitzer plasma friction ($T_i = T_e$, $\ln\Lambda_C = 15$) reaches $Q = 1$ at $k_BT_e = 3.40\,\mathrm{keV}$ ($180\,\mathrm{keV}$ D--T) and $5.38\,\mathrm{keV}$ ($100\,\mathrm{keV}$ D--T).

\suppsec{Exact Riesz WKB Action and Four-Channel Calibration}\label{sec:sn5}
Under the space-fractional Riesz kinetic Hamiltonian $\hat{H}_{\mu_L} = D_{\mu_L}(-\hbar^2\nabla^2)^{\mu_L/2} + \alpha_C/r$ ($\mu_L \in (1, 2]$), sub-barrier imaginary momentum inside $r \in (0, r_c]$ ($r_c = \alpha_C/E$) obeys $|p(r)| = [(\alpha_C/r - E)/D_{\mu_L}]^{1/\mu_L}$. Substituting $r = r_c x$ ($0 < x \le 1$) into $\tau_{\mu_L}(E) = (2/\hbar)\int_0^{r_c}|p(r)|\,dr$ yields an exact Euler Beta integral:
\begin{equation}
\tau_{\mu_L}(E) = \frac{2\alpha_C}{D_{\mu_L}^{1/\mu_L}\hbar}\,E^{-\frac{\mu_L-1}{\mu_L}}\int_0^1 x^{-1/\mu_L}(1-x)^{1/\mu_L}\,dx = \frac{2\alpha_C}{D_{\mu_L}^{1/\mu_L}\hbar}\,\frac{\pi/\mu_L}{\sin(\pi/\mu_L)}\,E^{-p},
\label{eq:s_riesz}
\end{equation}
where $p \equiv (\mu_L - 1)/\mu_L \in (0, 1/2]$ and $B(1-q, 1+q) = \Gamma(1-q)\Gamma(1+q) = \pi q/\sin(\pi q)$ for $q = 1/\mu_L$. Minimizing the Maxwellian exponent $\Phi_{\mu_L}(E) = E/(k_BT) + \tau_{\mu_L}(E)$ fixes $1/(k_BT) = p\,\tau_{\mu_L}(E_0)/E_0$, yielding $E_0(T) \propto T^{1/(1+p)} = T^{\mu_L/(2\mu_L-1)}$ and $\tau_{\mathrm{pl},\mu_L}(T) = [(p+1)/p]E_0/(k_BT) \propto T^{-p/(1+p)} = T^{-(\mu_L-1)/(2\mu_L-1)}$. To display the continuous thermal crossover between the bound Planck-oscillator plateau $\tau_{\mathrm{osc}}(T) = B_G/\sqrt{E_{\mathrm{osc}}(T)}$ and the continuum Gamow plasma law $\tau_{\mathrm{pl}}(T) \propto T^{-1/3}$, Main Text Fig.~\ref{fig:bridge}a plots the smooth $L^4$ interpolation $\tau(T) = [\tau_{\mathrm{osc}}(T)^{-4} + \tau_{\mathrm{pl}}(T)^{-4}]^{-1/4}$. Anchoring $\tau_{\mu_L}(E_{\mathrm{ref}}) = \tau_2(E_{\mathrm{ref}}) = B_G/\sqrt{E_{\mathrm{ref}}}$ gives $\ln[\sigma_{\mu_L}(E)/\sigma_2(E)] = (B_G/\sqrt{E_{\mathrm{ref}}})[(E_{\mathrm{ref}}/E)^{1/2} - (E_{\mathrm{ref}}/E)^p] \propto Z_1Z_2\sqrt{\mu}$ (Main Text Fig.~\ref{fig:bridge}b).

Finally, all laboratory discriminants in Main Text Table~\ref{tab:protocols} are normalized as self-calibrated four-channel double ratios using simultaneous \emph{in situ} reference monitors $Y_{\mathrm{anchor}}$ on active and null assemblies, propagating Fano burst variance $F_k \ge 1$ across all four channels:
\begin{equation}
\mathcal{R}_{\mathrm{cal}} \equiv \frac{Y_{\mathrm{sig}}(\text{active}) / Y_{\mathrm{anchor}}(\text{active})}{Y_{\mathrm{sig}}(\text{null}) / Y_{\mathrm{anchor}}(\text{null})}, \qquad
\left(\frac{\sigma_{\mathcal{R}}}{\mathcal{R}_{\mathrm{cal}}}\right)^2 = \frac{F_{\mathrm{sig,act}}}{N_{\mathrm{sig,act}}} + \frac{F_{\mathrm{anc,act}}}{N_{\mathrm{anc,act}}} + \frac{F_{\mathrm{sig,null}}}{N_{\mathrm{sig,null}}} + \frac{F_{\mathrm{anc,null}}}{N_{\mathrm{anc,null}}} + \sigma_{\mathrm{sys,res}}^2.
\label{eq:s_rcal}
\end{equation}
\par\endgroup
\end{document}